\documentclass[aps,prl,twocolumn,superscriptaddress,amsmath,amssymb,floatfix]{revtex4-2}
\usepackage[utf8]{inputenc}
\usepackage[T1]{fontenc}
\usepackage[dvipsnames]{xcolor}
\usepackage{tikz}
\usetikzlibrary{decorations.pathreplacing}
\usepackage[colorlinks=true,linkcolor=MidnightBlue,citecolor=MidnightBlue,urlcolor=MidnightBlue]{hyperref}

\newcommand{\Hmin}{H_{\min}}

\newcommand{\sym}{\Lambda_N}

\usepackage[normalem]{ulem}

\newcommand{\arXiv}[1]{\href{http://www.arXiv.org/abs/#1}{arXiv:#1}}
\renewcommand{\doi}[2]{\href{http://dx.doi.org/#2}{#1}}
\newcommand{\beq}{\begin{equation}}
\newcommand{\eeq}{\end{equation}}

\allowdisplaybreaks

\begin{document}

\title{Chiral Lieb--Liniger gas: Laughlin states, fermionization and Cherednik operators}

\author{Marine De Clerck}
\affiliation{DAMTP, University of Cambridge, Cambridge, United Kingdom}
\author{Oleg Evnin}
\affiliation{High Energy Physics Research Unit, Faculty of Science, Chulalongkorn University, Bangkok, Thailand}
\affiliation{Theoretische Natuurkunde, Vrije Universiteit Brussel (VUB) and International Solvay Institutes, Brussels, Belgium}
\author{Luc Vinet}
\affiliation{Centre de recherches math\'ematiques, Universit\'e de Montr\'eal, Montr\'eal (Qu\'ebec), Canada}

\begin{abstract}
We consider chiral bosons on a circle with contact interactions. The corresponding classical system was introduced by G\'erard and Grellier to study turbulent energy transfer in a Lax-integrable setting. The quantized version displays a remarkable assortment of quantum integrability features, including a hierarchy of many-body conservation laws with purely integer spectra.
We show how this model connects to a number of foundational aspects of superintegrability, quantum Hall effect and bosonization/fermionization.
These structures emerge as an extension of the algebraic approach to the Calogero--Sutherland model based on the Dunkl and Cherednik operators: the chiral particles, made distinguishable, are acted upon by commuting Cherednik operators whose eigenvalues are distinct nonnegative integers and whose properties provide a key to the quantum integrability structure. A laboratory realization of this model will reveal a panoramic view over the interface of integrable dynamics, quantum algebras, spectral graph theory, cutting-edge topics in nonlinear evolution and strongly correlated states of matter.
\end{abstract}

\maketitle

Much of our understanding of correlated quantum matter in low dimensions rests on exact results for a few models of interacting particles. Bosons with contact interactions on a line or a circle, the Lieb--Liniger gas, are solved by the Bethe ansatz \cite{LL63,Ya67}. Particles on a circle with inverse-square interactions, the Calogero--Sutherland model, have eigenfunctions given by Jack polynomials multiplied by a Jastrow factor, and the spectrum of free particles that obey a generalized exclusion principle \cite{Ca71,Su71,St89,LV96,Ha91,Po06}. In the lowest Landau level (LLL), the Laughlin state and its quasiholes \cite{La83} are the exact zero-energy states of model short-range interactions \cite{Ha83,TK85}, in particular of the contact interaction of bosons in a rotating trap \cite{WG00}, but, to our knowledge, the spectrum above them is not known in closed form.

This Letter is about a quantum gas that combines the signatures of these notable predecessors. We consider chiral bosons that occupy the nonnegative momentum modes, $e^{in\theta}$ with $n\ge0$, on a circle parametrized by $\theta\in[0,2\pi)$ and interact through a contact potential. This model can be seen as a quantization \cite{EP19} of a classical dynamical system  introduced by G\'erard and Grellier \cite{GG10,GG17} under the name of the cubic Szeg\H{o} equation to study turbulent energy transfer in a Lax-integrable setting, which went on to attract considerable attention as a subject in nonlinear dynamics \cite{PatrickICM}. Upon quantization, the Hamiltonian can be written \cite{EP19} as
\begin{equation}\label{eq:H}
H=\frac12\sum_{\substack{n,m,k,l\ge0\\ n+m=k+l}}a^\dagger_na^\dagger_ma_ka_l,\qquad [a_n,a^\dagger_m]=\delta_{nm}.
\end{equation} A systematic study of quantum integrability of this model was initiated in \cite{DE26} and its spectrum was obtained in \cite{DE26b} by constructing a basis, labeled by partitions, in which $H$ is upper-triangular.

The Hamiltonian \eqref{eq:H} conserves the number of bosons and their total momentum 
\begin{equation}
N={\textstyle \sum_k} a^\dagger_k a_k,\qquad M=\textstyle{\sum_k} \,k \,a^\dagger_k a_k, 
\end{equation}
and acts on the finite blocks $(N,M)$ spanned by the Fock states with these quantum numbers, whose dimension is the number of partitions of $M$ into at most $N$ parts \cite{EP19}. Since the Hamiltonian commutes with $M$, the kinetic term for linear dispersion, it can be added to the interaction $H$ without affecting the dynamics (dropping it corresponds to viewing the system in a frame rotating together with the waves).

A striking property of this interacting gas is that
the spectrum of
(\ref{eq:H})
consists entirely of integers. The model admits another quartic conserved operator
\begin{equation}\label{eq:Hmin}
\Hmin\!=\!\!\!\!\!\!\!\sum_{\substack{n,m,k,l\ge1\\ n+m=k+l}}
\!\!\!\!\!\min(n,m,k,l)\,a^\dagger_na^\dagger_ma_ka_l
+\sum_{k\ge1}k^2a^\dagger_ka_k,
\end{equation}
originally constructed in \cite{CDEHP22} and its spectrum is also made of integers, as are the spectra of the known higher conservation laws \cite{DE26}.

Here, we uncover the algebraic framework underlying
these integer spectra and use it to
make the quantum integrability structure manifest.
In the first-quantized picture, we find that the
zero-energy states of $H$ are
given by
the Laughlin wavefunction and its quasiholes, on which $\Hmin$ is
the Calogero--Sutherland Hamiltonian at coupling two.
To extend the solution to all energy sectors, we
first treat the particles as distinguishable, following
the strategy used in the algebraic solution of the
Calogero--Sutherland model
\cite{LV96}.
We construct new Dunkl operators and associated
commuting, self-adjoint Cherednik operators for each
particle. The latter, together with the permutations,
realize a degenerate affine Hecke algebra, and their
sum is $H+M$.
Their joint spectrum is simple and
consists of sequences of distinct nonnegative integers: an exclusion principle thus emerges even for
bosons. The joint eigenfunctions are
constructed recursively, and a complete eigenbasis of
the bosonic gas is obtained by symmetrization.
In the bosonic sector, consecutive quantum numbers
form clusters with additive energies, subject to a
mutual exclusion rule.
Equivalently, the spectrum admits a fermionic
representation in which the interaction energy resides
entirely in pairs of adjacent occupied sites of a semi-infinite
one-dimensional lattice.

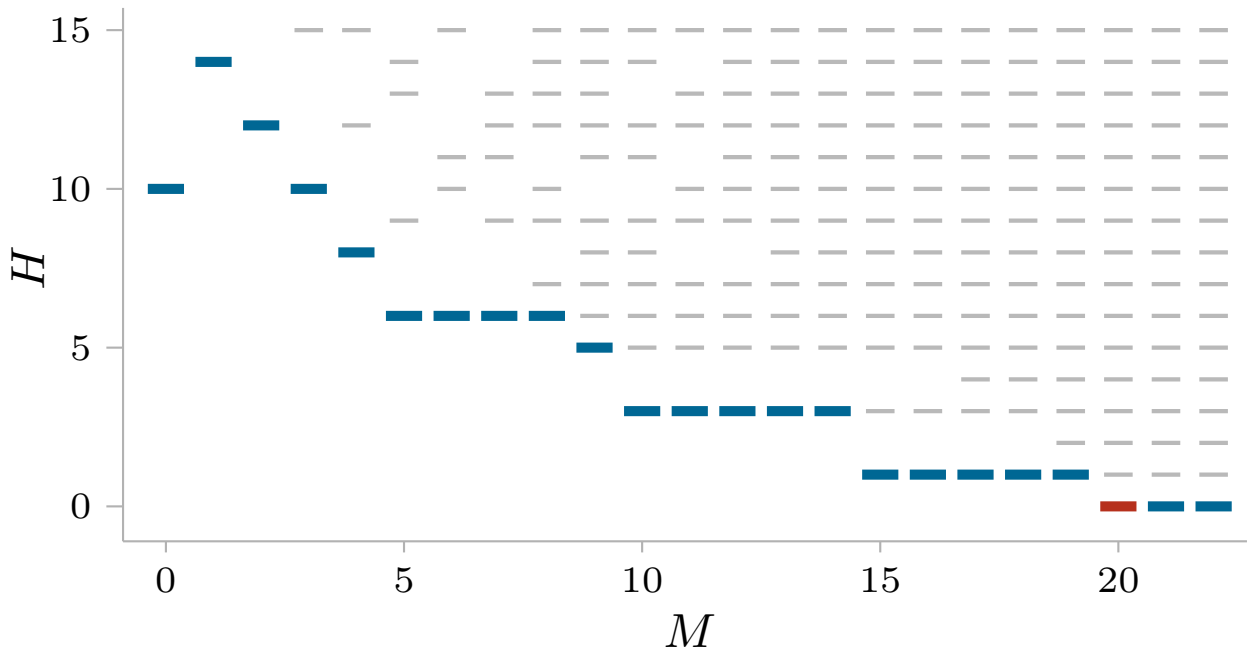
\begin{figure}[t]
\centering
\begin{tikzpicture}[x=0.315cm,y=0.21cm]
\draw[gray!60,line width=0.4pt] (-0.9,-1.1) -- (22.7,-1.1); \draw[gray!60,line width=0.4pt] (-0.9,-1.1) -- (-0.9,15.7);
\foreach \m in {0,5,10,15,20} {\draw[gray!60,line width=0.4pt] (\m,-1.1) -- (\m,-1.45); \node[below,font=\scriptsize] at (\m,-1.4) {\m};}
\foreach \h in {0,5,10,15} {\draw[gray!60,line width=0.4pt] (-0.9,\h) -- (-1.25,\h); \node[left,font=\scriptsize] at (-1.2,\h) {\h};}
\node[font=\small] at (11,-3.9) {$M$}; \node[font=\small,rotate=90] at (-2.9,7.5) {$H$};
\foreach \m/\h in {3/15,4/12,4/15,5/9,5/13,5/14,6/10,6/11,6/15,7/9,7/11,7/12,7/13,8/7,8/9,8/10,8/12,8/13,8/14,8/15,9/6,9/7,9/8,9/9,9/11,9/12,9/13,9/14,9/15,10/5,10/6,10/7,10/8,10/9,10/11,10/12,10/14,10/15,11/5,11/6,11/7,11/9,11/10,11/12,11/13,11/15,12/5,12/6,12/7,12/9,12/10,12/11,12/12,12/13,12/14,12/15,13/5,13/6,13/7,13/8,13/9,13/10,13/11,13/12,13/13,13/14,13/15,14/5,14/6,14/7,14/8,14/9,14/10,14/11,14/12,14/13,14/14,14/15,15/3,15/5,15/6,15/7,15/8,15/9,15/10,15/11,15/12,15/13,15/14,15/15,16/3,16/5,16/6,16/7,16/8,16/9,16/10,16/11,16/12,16/13,16/14,16/15,17/3,17/4,17/5,17/6,17/7,17/8,17/9,17/10,17/11,17/12,17/13,17/14,17/15,18/3,18/4,18/5,18/6,18/7,18/8,18/9,18/10,18/11,18/12,18/13,18/14,18/15,19/2,19/3,19/4,19/5,19/6,19/7,19/8,19/9,19/10,19/11,19/12,19/13,19/14,19/15,20/1,20/2,20/3,20/4,20/5,20/6,20/7,20/8,20/9,20/10,20/11,20/12,20/13,20/14,20/15,21/1,21/2,21/3,21/4,21/5,21/6,21/7,21/8,21/9,21/10,21/11,21/12,21/13,21/14,21/15,22/1,22/2,22/3,22/4,22/5,22/6,22/7,22/8,22/9,22/10,22/11,22/12,22/13,22/14,22/15} {\draw[gray!55,line width=0.8pt] (\m-0.3,\h) -- (\m+0.3,\h);}
\foreach \m/\h in {0/10,1/14,2/12,3/10,4/8,5/6,6/6,7/6,8/6,9/5,10/3,11/3,12/3,13/3,14/3,15/1,16/1,17/1,18/1,19/1,21/0,22/0} {\draw[MidnightBlue,line width=1.9pt] (\m-0.38,\h) -- (\m+0.38,\h);}
\draw[BrickRed,line width=1.9pt] (20-0.38,0) -- (20+0.38,0);
\end{tikzpicture}
\caption{Interaction energy $H$ of five bosons at each momentum $M$ (levels up to $15$). Blue: the lowest `yrast' level, often studied in relation to the LLL physics. Red: the Laughlin state; to its right, its quasiholes. Note the finite gap $+1$ above the Laughlin state.}
\label{fig:spectrum}
\end{figure}

\emph{The first-quantized representation.} %
Introduce the
position space annihilation operators
$\psi(\theta)=\sum_n a_n e^{in\theta}$ removing a particle
at point $\theta$ on a circle, and embed this circle in
the complex plane as $z=e^{i\theta}$, with $\psi$ and $\psi^\dagger$ analytically continued to $\mathbb{C}$ as $\psi(z)=\sum_n a_nz^n$ and $\psi^\dagger(z)=\sum_n a^\dagger_n/z^n$.
By the usual correspondence between the first and second
quantized pictures, a state of $N$ bosons, generically
given by
\beq\label{Nwavef}
\frac{1}{\sqrt{N!}}
\oint[dz]\,\,\Psi(z_1,\dots,z_N)\,
\psi^\dagger(z_1)\cdots\psi^\dagger(z_N)\,|0\rangle,
\eeq
is represented as its fully symmetric $N$-particle
wavefunction $\Psi$.
At fixed total momentum $M$, $\Psi$ is a homogeneous symmetric polynomial of
degree $M$.
With $[dz]=\prod_i dz_i/(2\pi i z_i)$ and the
contours taken along the unit circle, the Hardy inner
product $\langle f,g\rangle=\oint[dz]\,\overline{f(z)}g(z)$
is the usual quantum-mechanical inner product, and the
monomials are orthonormal.

We can act with (\ref{eq:H}) on (\ref{Nwavef}), also including the
kinetic energy $M$, to obtain the first-quantized representation
\begin{align}
(M+H)\Psi&=\sum_iz_i\frac{\partial\Psi}{\partial z_i}
+\sum_{i<j}\!\frac{z_i\Psi|_{z_j\to z_i}\!
-\!z_j\Psi|_{z_i \to z_j}}{z_i-z_j}\nonumber \\
&\equiv \sum_iz_i\frac{\partial\Psi}{\partial z_i}
+\sum_{i<j}\!h_{ij} \Psi,
\label{eq:contact}
\end{align}
where the interaction is expressed in terms of
{\it evaluations} of the wavefunction at coincident particle
positions.
This interaction is understood as the projection of the usual
two-body contact interaction $\delta(\theta_i-\theta_j)=\sum_{r\in\mathbb Z}
z_i^r/z_j^r$ on chiral states:
Each term transfers $r$ units of momentum from particle
$j$ to particle $i$.
Projection onto the chiral modes restricts the allowed
transfers for particles with momenta $p,q$ to
$-p\leq r\leq q$.
The projected contact interaction $h_{ij}$ thus acts as
\begin{equation}\label{eq:hij}
h_{ij}z_i^p z_j^q
=\sum_{r=-p}^{q}z_i^{p+r}z_j^{q-r}
=\frac{z_i^{p+q+1}-z_j^{p+q+1}}{z_i-z_j}.
\end{equation}
On any polynomial wavefunction, the action of (\ref{eq:hij}) agrees with (\ref{eq:contact}).

\emph{Laughlin states.} %
The operators $h_{ij}$ in \eqref{eq:contact} are positive
semidefinite,
since, at fixed pair momentum $d$, their matrix
in the orthonormal monomial basis has all entries equal
to one. The kernel of $H$ is then determined by $h_{ij}\Psi=0$ for
every $(ij)$, so $\Psi$ vanishes whenever two particles meet.
Bosonic symmetry requires these zeros to be at least
double. Hence
\begin{equation}\label{eq:kernel}
\ker H=\sym\Delta^2,\qquad
\Delta=\prod_{i<j}(z_i-z_j),
\end{equation}
with $\sym$ representing symmetric polynomials $f$
in $z_k$.
The zero-energy states \eqref{eq:kernel}
are the Laughlin state $\Delta^2$ and its quasihole
excitations $f\Delta^2$.
The same polynomials describe the zero-energy
states of bosons with contact interactions in the LLL
\cite{Ha83,La83,WG00}, although the inner products differ:
Hardy here and Bargmann in the LLL. The zero-energy spaces coincide, but the matrix elements of the contact interaction, and thus the excitation spectra, are different. The chiral gas provides an exactly solvable analog
of the bosonic LLL problem. Here, the entire
excitation spectrum is accessible analytically.

The lowest interaction energy at each momentum
defines the `yrast' line \cite{Mo99,BP99,yrastrev}, shown
in Fig.~\ref{fig:spectrum}. It first reaches zero at
$M=N(N-1)$, with the Laughlin state.
Whether the gap above the Laughlin state remains bounded
away from zero as the particle number increases is a
central question in quantum Hall physics \cite{Rougerie19}.
Here, at $M=N(N-1)$, the integer spectrum of $H$ ensures
an interaction-energy gap of at least one in our
units, independently of $N\geq2$.

\emph{The Calogero--Sutherland Hamiltonian.} %
Acting on (\ref{Nwavef}) with
(\ref{eq:Hmin}), we obtain the first-quantized expression
\begin{align}
\Hmin \Psi
&=\sum_{i=1}^N
\left(z_i\frac{\partial}{\partial z_i}\right)^2\Psi\label{eq:HminFirstQuantization}\\
&+2\sum_{i<j}\frac{z_iz_j\Big(
\Psi|_{z_j\to z_i}+\Psi|_{z_i\to z_j}
-2\Psi\Big)}{(z_i-z_j)^2}.\nonumber
\end{align}
To arrive at this formula, one must resum a series with the $\min$-function,
similar to \cite{CF}.
On $\ker H$,
both evaluation terms in (\ref{eq:HminFirstQuantization}) vanish. The remaining
two-body term is a multiplication operator.
Using $(z_i-z_j)^2=-4z_iz_j
\sin^2[(\theta_i-\theta_j)/2]$
with $z_j=e^{i\theta_j}$,
we recover
the Calogero--Sutherland Hamiltonian
\begin{equation}\label{eq:CS}
\Hmin=-\sum_i\frac{\partial^2}{\partial\theta_i^2}
+\sum_{i<j}\sin^{-2}
\left(\frac{\theta_i-\theta_j}2\right)
\end{equation}
at coupling two (Dyson index $\beta=4$), whose ground state is
$\prod_{i<j}\sin^2\frac{\theta_i-\theta_j}2$
\cite{Su71}; within the chiral subspace,
the Laughlin state is the lowest eigenstate of \eqref{eq:CS}, obtained from the ground
state by multiplication with the
collective phase factor $\prod_i z_i^{N-1}$,
giving total momentum $M=N(N-1)$.
Consequently the polynomials $\Delta^2P^{(1/2)}_\mu$,
with $P^{(1/2)}_\mu$ the Jack polynomials of parameter
$1/2$ \cite{St89,Ma95} and $\mu$ a partition of
$M-N(N-1)$ into at most $N$ parts, form an orthogonal
eigenbasis of $\Hmin$ on $\ker H$,
at fixed $M$,
with
$$
\Hmin\,\Delta^2P^{(1/2)}_\mu
=\sum_{i=1}^N\lambda_i^2\;\Delta^2P^{(1/2)}_\mu,
\quad \lambda_i=\mu_i+2(N-i),
$$
giving an additive, free-particle form of the spectrum,
with quasi-momenta $\lambda_i$ obeying Haldane's
generalized exclusion rule
$\lambda_i-\lambda_{i+1}\ge2$ \cite{Ha91}.

\emph{Dunkl and Cherednik operators.} Can the algebraic
structure of Calogero--Sutherland be extended beyond the
zero-energy sector? The exchange-operator approach to the
Calogero--Sutherland model treats the particles as
distinguishable \cite{Po92,BGHP93,Ch91,LV96}: after separating out the Jastrow
factor, the Hamiltonian with exchange operators inserted becomes a sum of squares of commuting Cherednik operators, one per particle, acting on all polynomials; on symmetric polynomials it reduces to the original Hamiltonian. The Cherednik operators admit simple commutation relations with a raising operator \cite{KS97} and permutations, allowing for a recursive construction of their joint eigenfunctions. Symmetrization of these eigenfunctions yields the bosonic wavefunctions on which symmetric polynomials in the conserved quantities are diagonal. Gutkin's
operators for Yang's gas follow the same idea \cite{Gu82,HO97}.

To apply this strategy to the chiral gas, we note that
Eq.~\eqref{eq:contact} defines an operator on all polynomials
$\mathcal P_N=\mathbb C[z_1,\ldots,z_N]$, with homogeneous part $\mathcal P_N^M$ at degree $M$. Without bosonic
symmetry, vanishing at particle coincidences requires only
one Vandermonde factor: $\ker H=\mathcal P_N\Delta$.
Consider the rational Dunkl operators \cite{Du89} at coupling one,
$T_i=\partial_i+\sum_{j\ne i}(1-s_{ij})/(z_i-z_j)$,
where $s_{ij}$ exchanges $z_i$ and $z_j$ and $\partial_i=\partial/\partial z_i$.
The numerators vanish at coincidence, so the $T_i$ preserve
polynomials. To act on the zero-energy states $f=g\Delta$,
conjugate by $\Delta$:
$D_i=\Delta T_i\Delta^{-1}=\partial_i+\sum_{j\ne i}s_{ij}/(z_i-z_j)$. The coupling is one here, and two in \eqref{eq:CS}, because only one factor $\Delta$
has been removed: for bosonic $\Psi=g\Delta$, $g$ is antisymmetric and
supplies the second one.
On polynomials $f$ outside of the kernel of $H$, $D_i f$ may have a simple pole at $z_i=z_j$ with residue $e_{ij}f=f|_{z_i\to z_j}$, the same evaluation
that enters the contact interaction and vanishes on $\ker H$.
To extend the Dunkl operators to all polynomials, we subtract
these poles:
\begin{equation}
\nabla_i= D_i - \sum_{j\neq i } \frac{e_{ij}}{z_i-z_j}  = \partial_i+\sum_{j\ne i}\frac{s_{ij}-e_{ij}}{z_i-z_j}.
\end{equation}
The numerators now vanish at coincidence, so $\nabla_i$ preserves
$\mathcal P_N$ and agrees with $D_i$ on $\ker H$.
Remarkably, this desingularization preserves commutativity:
$[\nabla_i,\nabla_j]=0$ \cite{SM}.

From these new Dunkl operators, we construct the
associated Cherednik operators
\begin{equation}\label{eq:Y}
Y_i=\nabla_iz_i-1+\sum_{j>i}s_{ij}.
\end{equation}
They commute, are selfadjoint, satisfy with the transpositions $s_i=s_{i,i+1}$ the Hecke commutation relations of the degenerate affine Hecke algebra \cite{Dr86,Lu89,Ch91}:
\beq
\label{eq:HeckeRelations}
s_iY_i-Y_{i+1}s_i=1,\quad s_iY_j=Y_js_i\quad\mbox{if}\quad j\ne i,i+1,
\eeq
and add up to the energy in (\ref{eq:contact}):
\begin{equation}\label{eq:sumY}
Y_1+\dots+Y_N=M+H.
\end{equation}
The Hecke relations imply that symmetric polynomials in the $Y_i$
commute with permutations. Since the $Y_i$ preserve degree and
commute, these polynomials also commute with $M$ and $H$ and
give mutually commuting conserved operators of the bosonic gas \cite{footnotekerH}.

\emph{Joint spectrum and eigenfunctions.} Unlike their
Calogero--Sutherland counterparts, the $Y_i$ are not triangular
on monomials. Nevertheless, their joint spectrum is simple and can
be determined exactly. Write $Y_i v_y=y_i v_y$. The quantum numbers
$y=(y_1,\ldots,y_N)$ are distinct nonnegative integers. When a sequence is read from right to left, we find that an entry contributes to the total momentum if its
predecessor (the integer one less than itself) has not yet been read,
and to the interaction energy otherwise,
by \eqref{eq:sumY}. The sequences with total
momentum $M$ are thus associated with eigenfunctions of degree $M$; we denote their set by $\mathcal Y_{N,M}$.
For instance, $y=(3,0,2)$ gives $M=0+2=2$ and $H=3$.

Two elementary operations allow us to construct the joint
eigenfunctions recursively: adding a particle at rest and raising the
total momentum by one unit. This is suggested by the orthogonal
decomposition $\mathcal P_{N+1}^M=\mathcal P_N^M\oplus
z_0\mathcal P_{N+1}^{M-1}$ \cite{decompP}. We proceed by induction on $N+M$, starting
from constants and one-particle monomials. Let $\tilde Y_0,\ldots,\tilde Y_N$ be
the Cherednik operators of the enlarged system, with the added particle
assigned number 0.

Consider first an $N$-particle joint eigenfunction $v_y$ to
which we add a particle at rest, so that $v_y$ remains independent of $z_0$.
The original quantum numbers are unchanged since $\tilde Y_jv_y=Y_jv_y$
for $j>0$. The nonzero spectral components of $v_y$ with respect to
$\tilde Y_0$ are thus joint eigenfunctions of the enlarged system. The key to
their determination is the product formula \cite{SM},
\begin{equation}\label{eq:spectralIdentity}
\big\langle v_y,(1-x\tilde Y_0)^{-1}v_y\big\rangle=\prod_{l=1}^N\frac{1-y_lx}{1-(y_l+1)x}\,\|v_y\|^2 
\end{equation}
The possible quantum numbers of the added particle can be read
directly from this identity. By self-adjointness, the left-hand side is
$\sum_u\|(v_y)_u\|^2/(1-ux)$, where $(v_y)_u$ is the projection onto
the $u$-eigenspace of $\tilde Y_0$. On the right, the factors telescope over
each maximal run of consecutive integers $\{\sigma,\ldots,\rho-1\}$,
leaving $(1-\sigma x)/(1-\rho x)$. The poles at $x=1/u$ and the nonzero
constant term of the partial fraction expansion give the possible
values of $u$: the first integer after any run, or zero if unoccupied.
Exclusion thus emerges
from the product formula. The corresponding eigenfunctions $v_{(u,y)}$
are obtained by applying the spectral projector
$\prod_{u'\ne u}(\tilde Y_0-u')/(u-u')$ to $v_y$, the product running over the
other accessible values. Since $u$ is placed first, it conserves the momentum: either $u-1\in y$ or $u=0$. Accordingly, the projector preserves the degree. These are precisely the admissible sequences
whose tail $y$ belongs to $\mathcal Y_{N,M}$.

The remaining eigenfunctions have quantum numbers $(u,y)$ with
$y\notin\mathcal Y_{N,M}$. They are obtained using the raising operator
of Knop and Sahi \cite{KS97},
\begin{equation*}
(\Gamma f)(z_0,\ldots,z_N)=z_0 f(z_1,\ldots,z_N,z_0).
\end{equation*}
Its intertwining relations,
$$
\tilde Y_{j+1}\Gamma=\Gamma \tilde Y_j\quad\mbox{at}\quad 0\leq j<N,\quad
\tilde Y_0\Gamma=\Gamma(\tilde Y_N+1)+\Upsilon.
$$
differ from those of Calogero--Sutherland by a defect $\Upsilon$,
whose image is independent of $z_0$ and satisfies the commutation
\begin{equation}\label{eq:CommutationUpsilonCherednik}
Y_{l+1}\,\Upsilon=\Upsilon\,\tilde Y_l\qquad(0\le l\le N-1).
\end{equation}
For the remaining admissible sequences the added particle raises the momentum, so $u>0$ and $u-1$ is absent
from $y$. The sequence $(y,u-1)$ has total momentum $M-1$, so its
eigenfunction exists by induction. On it, the defect vanishes, or else $\Upsilon v_{(y,u-1)}$ is an eigenfunction with eigenvalue $y$ by \eqref{eq:CommutationUpsilonCherednik}, which contradicts the assumption. The defect thus vanishes whenever the raising operation is
needed, and $\Gamma v_{(y,u-1)}$ is a joint eigenfunction.

The two operations together produce every admissible sequence.
Their number, $\binom{N+M-1}{N-1}$ for $N$ particles, equals the dimension
of $\mathcal P_N^M$ \cite{SM}, establishing completeness
and simplicity of the joint spectrum. (As a byproduct, $H$ on $\mathcal P_N^M$ is $N(N-1)/2$ plus
the adjacency matrix of the simplicial rook graph $SR(N,M)$,
whose spectrum is known to be integral \cite{MW15,BCHV16}. Our construction gives this spectrum with its
multiplicities; the consequences for these graphs will be presented in \cite{graph}.)

\emph{Bosons and clusters.} We now return to the bosonic gas by symmetrizing
the eigenfunctions $v_y$. The Hecke relations determine which
sequences of quantum numbers survive symmetrization.
Let $P$ denote symmetrization. By \eqref{eq:HeckeRelations}, if
$y_i-y_{i+1}=\pm1$, then $s_i v_y=\pm v_y$. Thus $Pv_y$ vanishes when
two adjacent entries are consecutive integers in increasing order due to $P=Ps_i$.
If $|y_i-y_{i+1}|>1$, interchanging the two entries gives proportional
symmetrizations \cite{SM}. Consequently, only those sequences in which $k+1$ stands to the left of $k$ whenever both occur survive symmetrization.
All such arrangements of a given set have proportional symmetrizations. There is thus exactly one bosonic joint eigenstate
$f_{\mathbb S}$ for each set $\mathbb S$ of $N$ distinct nonnegative
integers, with
\begin{equation}\label{eq:fS}
\Phi(Y_1,\dots,Y_N)\,f_{\mathbb S}=\Phi(\mathbb S)f_{\mathbb S}
\end{equation}
for every symmetric polynomial $\Phi$.

Bosonic symmetry thus gives a particularly simple physical interpretation
of the spectral rule. Decompose $\mathbb S$ into maximal runs of
consecutive integers, or \emph{clusters}, of the form
$\{\sigma_a,\sigma_a+1,\dots,\sigma_a+\mu_a-1\}$, separated by at least one unoccupied
integer. Since the elements of each run occur in decreasing relative
order before symmetrization, only its smallest element $\sigma_a$ contributes
to the total momentum, while the remaining elements contribute to the
interaction energy:
\begin{equation}\label{eq:HS}
M=\sum_a \sigma_a,\quad H=\sum_a \frac{(\mu_a-1)(\mu_a+2\sigma_a)}2.
\end{equation}
A cluster of length $\mu_a$ carries the momentum $\sigma_a$, referred to as `cluster momentum', and its contribution to $H$
is precisely the maximum interaction energy of an isolated gas of $\mu_a$
bosons at that momentum \cite{DE26b}. The spectrum is therefore that of clusters of bosons
with additive energies, subject only to the mutual exclusion rule
$\sigma_a+\mu_a<\sigma_{a+1}$. These clusters are quantum analogs of the classical solitons
of the cubic Szeg\H{o} equation \cite{DE26b}.

The cluster momenta also determine the spectrum of $\Hmin$.
Its extension to all polynomials commutes with every $Y_i$ and acts
on $v_y$ by the sum of the squares of the entries contributing to the
momentum \cite{SM}. Hence, on the bosonic eigenstates,
\begin{equation*}
\Hmin f_{\mathbb S}=\left(\sum_a \sigma_a^2\right)f_{\mathbb S}.
\end{equation*}
These eigenvalues of $H$ and $\Hmin$ map directly to those derived in
\cite{DE26b} as the sets $\mathbb S$ at fixed $N$ and $M$ correspond one-to-one with partitions of $M$ units into at most $N$ parts \cite{footnoteY2}.

We can now also determine the exact Laughlin gap. Starting from the
Laughlin set $\{0,2,\dots,2N-2\}$, replace $2$ by $1$ and increase the
largest entry by two. For $N\geq3$, this preserves $M=N(N-1)$ and creates
a single cluster of length two, $\{0,1\}$, of interaction energy one. The gap at the
Laughlin momentum is therefore exactly one for all $N\geq3$.

\begin{figure}[t]
\centering
\begin{tikzpicture}[x=0.56cm,y=0.62cm]
\tikzset{occ/.style={circle,fill=MidnightBlue,inner sep=2.1pt},emp/.style={circle,draw=gray!70,inner sep=2.1pt},head/.style={circle,draw=BrickRed,line width=1pt,inner sep=3.4pt}}
\node[anchor=west] at (-1.9,0) {\small (a)};
\foreach \s in {0,...,11} {\node[emp] at (\s,0) {};}
\foreach \s in {0,1,4,5,6,9} {\node[occ] at (\s,0) {};}
\foreach \s in {0,4,9} {\node[head] at (\s,0) {};}
\foreach \s in {0,...,11} {\node[below=2pt,font=\scriptsize] at (\s,0) {\s};}
\draw[decorate,decoration={brace,amplitude=3pt}] (-0.25,0.35) -- (1.25,0.35) node[midway,above=2pt,font=\scriptsize] {$\mu=2$, $\sigma=0$};
\draw[decorate,decoration={brace,amplitude=3pt}] (3.75,0.35) -- (6.25,0.35) node[midway,above=2pt,font=\scriptsize] {$\mu=3$, $\sigma=4$};
\draw[decorate,decoration={brace,amplitude=3pt}] (8.75,0.35) -- (9.25,0.35) node[midway,above=2pt,font=\scriptsize] {$\mu=1$, $\sigma=9$};
\node[anchor=west] at (-1.9,-1.8) {\small (b)};
\foreach \s in {0,...,7} {\node[emp] at (\s,-1.8) {};}
\foreach \s in {0,2,4,6} {\node[occ] at (\s,-1.8) {};}
\foreach \s in {0,2,4,6} {\node[head] at (\s,-1.8) {};}
\node[anchor=west,font=\scriptsize] at (7.7,-1.8) {Laughlin state, $N=4$};
\node[anchor=west] at (-1.9,-3.2) {\small (c)};
\foreach \s in {0,...,7} {\node[emp] at (\s,-3.2) {};}
\foreach \s in {3,4,5,6} {\node[occ] at (\s,-3.2) {};}
\node[head] at (3,-3.2) {};
\node[anchor=west,font=\scriptsize] at (7.7,-3.2) {highest energy, $(4,3)$};
\node[anchor=west] at (-1.9,-4.6) {\small (d)};
\foreach \s in {0,...,7} {\node[emp] at (\s,-4.6) {};}
\foreach \s in {0,1,2,3} {\node[occ] at (\s,-4.6) {};}
\node[head] at (0,-4.6) {};
\node[anchor=west,font=\scriptsize] at (7.7,-4.6) {bosons at rest, $N=4$};
\end{tikzpicture}
\caption{Eigenstates of the bosonic gas as sets $\mathbb{S}$ of occupied sites. The clusters are contiguous regions of occupied sites (in blue), their first sites (circled) are the cluster momenta, and the pairs of adjacent occupied sites determine the eigenvalues of $H$. (a) $\mathbb{S}=\{0,1,4,5,6,9\}$: $M=0+4+9$, $H=1+5+6$, $\Hmin=0^2+4^2+9^2$. (b) The Laughlin state $\Delta^2$ of four bosons, at $M=N(N-1)=12$. (c) The state of highest energy at $(N,M)=(4,3)$: $H=4+5+6$. (d) Four bosons at rest: $H=1+2+3$. The sites of (b)--(d) are numbered as in (a).}
\label{fig:labels}
\end{figure}
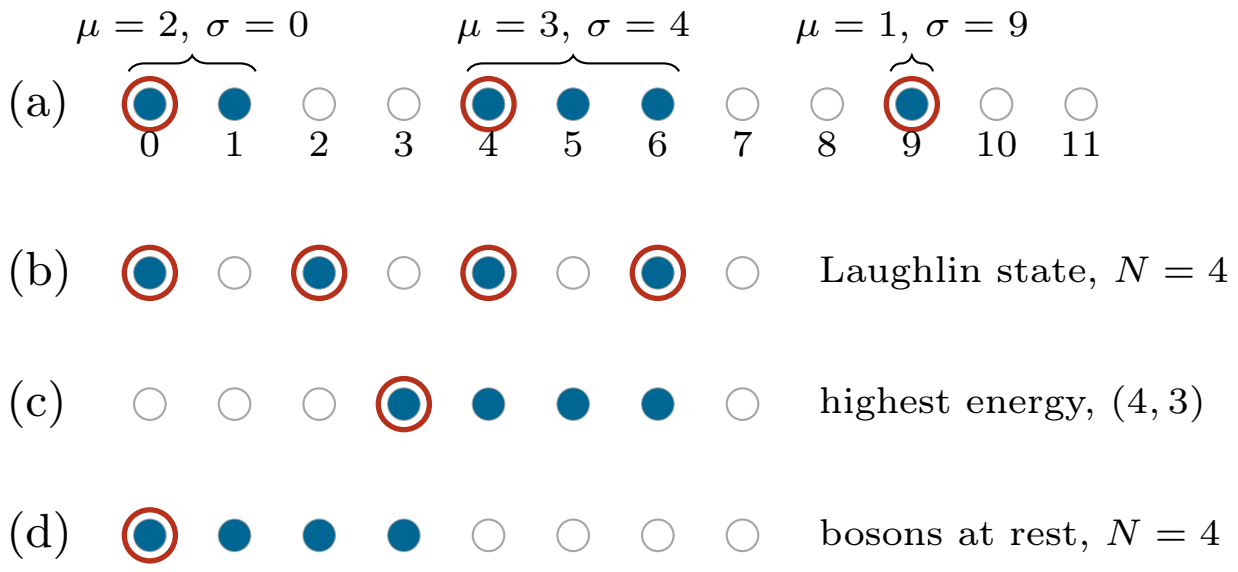

\emph{Fermionization.} A set $\mathbb{S}$ can be equivalently
interpreted as a configuration of fermions on the lattice of nonnegative
integers (Fig.~\ref{fig:labels}): the site $s$ has the occupation number
$n_s=1$ if $s\in\mathbb{S}$ and $n_s=0$ otherwise. This correspondence between normalized bosonic eigenstates and fermionic occupation
states defines a unitary equivalence. The images of the conserved operators
under this transformation take the particularly simple form:
\begin{align}\label{eq:fermions}
&N=\sum_sn_s,\qquad M=\sum_ss\,n_s(1-n_{s-1}),\\
&H=\sum_ss\,n_sn_{s-1},\qquad
\Hmin=\sum_ss^2\,n_s(1-n_{s-1}),\nonumber
\end{align}
with $s\geq0$, $n_{-1}\equiv 0$, and
$n_s=c^\dagger_s c_s$ in terms of the fermionic
creation-annihilation operators. 
The momentum
is carried by the first occupied site
of each cluster and the Hamiltonian
becomes a nearest-neighbor
interaction with no hopping. The bosonic states
in $\ker H$ are the configurations without adjacent occupied sites,
recovering Haldane's exclusion rule with minimum spacing two \cite{Ha91}.

Interestingly, the two bases involved in this fermionization arise from the same Cherednik
operators. While symmetrization yields $f_{\mathbb{S}}$,  antisymmetrization
selects sequences
in which the
elements of each run of consecutive
integers occur in increasing relative
order and yield the Slater determinants $a_{\mathbb{S}}=\det(z_i^{s_j})$ \cite{SM}, the
first-quantized representatives of
the fermionic occupation
states. The symmetric functions of the $Y_i$ have
the same eigenvalues on $f_{\mathbb S}$ and $a_{\mathbb S}$, although the contact interaction vanishes on the latter. Since $\sum_i Y_i = H+M$, the physical fermionic momentum, i.e.~the degree of $a_{\mathbb{S}}$, is related to the bosonic momentum and interaction energy by
$
M_F = \sum_{s\in\mathbb{S}} s = M_B+H_B \,.
$
Finding an explicit relation between the bosonic
operators $a_k$ and the fermionic operators $c_s$, in the spirit of the
Jordan--Wigner transformation \cite{JW}, remains an open problem.

\emph{Real-world implementation.} Resonant systems, with the Hamiltonians
$\sum_{n+m=k+l}C_{nmkl}\,a^\dagger_na^\dagger_ma_ka_l$,
govern slow energy transfer between the modes of weakly nonlinear
systems whose linear frequencies are equally spaced, including bosons
in a harmonic trap \cite{Ev21}. The challenge in realizing our model
is to make the coefficients $C_{nmkl}$ (approximately) constant.

One promising optical setting for approximating (\ref{eq:H}) is offered by Kerr ring resonators
\cite{Chembo16,Yuan20}. With negligible coupling between
counterpropagating modes, nearly equidistant resonances and approximately
constant mode overlaps over a selected frequency window, the four-photon
interaction approaches that of \eqref{eq:H}. Dispersion engineering and
auxiliary resonators offer possible means of defining such a window
\cite{Moille23,Dutt22}. Within the isolated window, at fixed total momentum $M$, only modes with
indices $0,\ldots,M$ are needed. The main challenges are to suppress
scattering outside the selected window and maintain coherence on the
timescale of the nonlinear interaction, particularly in the few-photon
regime.
In this era of emerging quantum simulators, purely synthetic scenarios are also worth exploring, with the interactions of physical
modes engineered through extra ancillary modes, as in `transmon'  approaches \cite{Hann19}. A distinctive experimental signature would be the periodicity of the dynamics, with exact recurrence at time $2\pi$ in our units for the ideal interaction Hamiltonian. 
\vspace{3mm}

To conclude, the chiral Lieb--Liniger gas combines contact
interactions with an algebraic structure extending that of the
Calogero--Sutherland model. Its solution reveals how generalized exclusion,
cluster decomposition and fermionization emerge from an explicit set of commuting Cherednik
operators. The Laughlin state and its quasiholes are part of an exactly
solvable spectrum, with a finite interaction-energy gap at the Laughlin
momentum. Further exploration of the Cherednik operators will elucidate the structure of higher conservation laws and provide closed combinatorial formulas for the eigenfunctions. 
What we have at our disposal is thus an exactly solvable bosonic model
with a dynamically rich classical limit \cite{GG17,PatrickICM} that displays distinctive experimental
signatures and connects directly to quantum Hall physics.\vspace{3mm}

\begin{acknowledgments}
\emph{Acknowledgments.} We thank Sergey Derkachev for encouraging one of us to use the first-quantized representation \eqref{eq:contact} back in March 2026, although we did not have a good strategy
to proceed at that point. The same representation re-emerged independently from completely different reasoning a number of months later to
form a basis for the considerations in this Letter. We furthermore thank Vincent Caudrelier, Oleg Chalykh, L\'aszl\'o Feh\'er, Stephen Griffeth, Luc Lapointe and Jan Felipe van Diejen for discussions on related topics. The research of L.V. is supported in part by a Discovery Grant from the
Natural Sciences and Engineering Research Council of Canada (NSERC). M.D.C. is supported by a Leverhulme Early Career Fellowship and partly supported by the STFC consolidated grant ST/X000664/1.
\end{acknowledgments}

\emph{AI use disclosure.} Claude Opus 5.5, Claude Fable 5.1 (Anthropic)
and ChatGPT Pro (GPT-6.2, OpenAI) were used under the guidance of the
authors for the exploration of certain aspects of the model. The generated technical results were independently verified by the authors and the content of this Letter reflects their developed understanding. The AI models assisted with the
preparation and revision of the manuscript. The Python scripts for the figures were written with their
assistance.

\onecolumngrid

\onecolumngrid
\clearpage


\begin{thebibliography}{99}
\bibitem{footnotekerH}On $\ker H=\mathcal P_N\Delta$, the evaluation terms disappear and
$\Delta^{-1}Y_i\Delta=z_i\partial_i+
\sum_{j\ne i}\frac{z_i(1-s_{ij})}{z_i-z_j}+\sum_{j<i}s_{ij}$.
These are the ordinary Cherednik operators of the
Calogero--Sutherland model with exchange at coupling one
\cite{LV96}, up to reversal of the variable order and a shift.
\bibitem{decompP}A monomial of degree $M$ in $N+1$ particle coordinates $\{z_0,z_1,\dots,z_N\}$ either has particle 0 at rest, and so it is a $z_0$-independent monomial of degree $M$ in $N$ particle coordinates $\{z_1,\dots,z_N\}$, or it depends on $z_0$ and can be written as $z_0$ times a monomial of degree $M-1$ in $N+1$ particle coordinates $\{z_0,z_1,\dots,z_N\}$.
\end{thebibliography}
\end{document}


\title{Supplemental Material for\\ ``Chiral Lieb–Liniger gas: Laughlin states, fermionization and Cherednik operators''}

\author{Marine De Clerck}
\affiliation{DAMTP, University of Cambridge, Cambridge, United Kingdom}
\author{Oleg Evnin}
\affiliation{High Energy Physics Research Unit, Faculty of Science, Chulalongkorn University, Bangkok, Thailand}
\affiliation{Theoretische Natuurkunde, Vrije Universiteit Brussel (VUB) and International Solvay Institutes, Brussels, Belgium}
\author{Luc Vinet}
\affiliation{Centre de recherches math\'ematiques, Universit\'e de Montr\'eal, Montr\'eal (Qu\'ebec), Canada}

\maketitle

This Supplemental Material contains the derivations and proofs behind the statements of the Letter.
Section~\ref{sec:position} rewrites the second-quantized Hamiltonians $H$ and $\Hmin$ of the Gérard-Grellier system in position space, where they describe chiral bosons with a contact interaction.
The rest of the material solves the model with Dunkl and Cherednik operators.
As for the Calogero--Sutherland model, this is done by extending the Hamiltonian from the symmetric polynomials to all polynomials, treating the particles as distinguishable.
On this larger space, $H$ plus the total momentum $M$ is the sum of $N$ commuting Cherednik operators, one for each particle, which Section~\ref{sec:cherednik} introduces together with their algebraic properties.
Their joint spectrum is simple, and their joint eigenvectors can be built recursively.
Section~\ref{sec:added} proves the key product formula, Eq.~\letter{14}, for the Cherednik operator of an added particle on which the recursive construction relies, and Section~\ref{sec:spectrum} determines the spectrum by induction on $N$ and $M$.
The symmetric functions of the Cherednik operators preserve the bosonic sector and provide conserved charges of the chiral gas.
Finally, Section~\ref{sec:bosfer} obtains the bosonic eigenstates of the Gérard-Grellier model by symmetrizing the joint eigenvectors in the larger space, and the fermionic states that underlie the fermionic reading of the spectrum in Eq.~\letter{18} by antisymmetrization.
Section~\ref{ref:Hmin} shows that $\Hmin$ extended to distinguishable particles is diagonal on the joint eigenvectors of the Cherednik operators and acts on them by the sum of the squares of the cluster momenta, which gives the spectrum of $\Hmin$ on the bosonic states.

\emph{Conventions.}
A state $|\Psi\rangle$ of $N$ bosons is described by its wavefunction
\begin{equation}\label{eq:Wavefunction}
\Psi(z_1,\dots,z_N)=\frac1{\sqrt{N!}}\,\langle0|\psi(z_1)\cdots\psi(z_N)|\Psi\rangle,\qquad \psi(z)=\sum_{n\ge0}z^na_n ,
\end{equation}
a symmetric polynomial in the variables $z_j=e^{i\theta_j}$.
The space of polynomials in $N$ particles $\cP_N=\C[z_1,\dots,z_N]$ is endowed with the inner product
\begin{equation}\label{eq:inner}
\langle f,g\rangle=\oint\prod_{j}\frac{d\theta_j}{2\pi}\;\overline{f}\,g ,
\end{equation}
for which the monomials $z^\eta=z_1^{\eta_1}\cdots z_N^{\eta_N}$ are orthonormal.
$\cP_N^M$ is the space of homogeneous polynomials of degree $M$ and has dimension $\binom{M+N-1}{N-1}$.
The wavefunction of $N$ distinguishable particles is a polynomial in $\cP_N$, with basis elements $z^\eta$, with $\eta$ a list of $N$ nonnegative integers, describing the state in which the particle $i$ has the momentum $\eta_i$, and $\nh_i=z_i\partial_{z_i}$ is the momentum of the particle $i$.
The bosonic states \eqref{eq:Wavefunction} are the symmetric polynomials $\sym\subset\cP_N$, and $\sym^M=\sym\cap\cP_N^M$ is the space of $N$ indistinguishable particles with total momentum $M$.

\section{The chiral gas in position space}\label{sec:position}

This section derives equations (5) and \letter{8}. 
Using the standard dictionary between second and first quantization:
\begin{itemize}
    \item a one-body operator $\sum_nf(n)\,a_n^\dagger a_n$ acts on wavefunctions \eqref{eq:Wavefunction} as $\sum_if(\nh_i)$ with $\nh_i=z_i\partial_{z_i}$ the momentum of the particle $i$,
    \item a momentum-conserving two-body operator $\sum_{n+m = k +l}C_{nmkl}a_n^\dagger a_m^\dagger a_k a_l$ acts on pairs of particles with labels ($i,j$) and momentum $(k,l)$ in $\Psi$ as $V_{ij}(z_i^kz_j^l)=\sum_{n,m\geq0}^{n+m=k+l}C_{nmkl}z_i^nz_j^m$. This produces a state with wavefunction $\sum_{n,m,k,l}^{n+m=k+l} C_{nmkl} \sum_{i\neq j} z_i^n z_j^m [z_i^kz_j^l]\Psi$, with $[z_i^kz_j^l]\Psi$ denoting the coefficient of $z_i^kz_j^l$ in $\Psi$.
\end{itemize}
\subsection*{First-quantized representation of $H$} 
We apply the dictionary first to the Hamiltonian
\begin{equation}\label{eq:H}
H=\frac12\sum_{\substack{n,m,k,l\ge0\\ n+m=k+l}}a^\dagger_na^\dagger_ma_ka_l,
\end{equation}
with $C_{nmkl} = \frac12$. Using the geometric series expansion in $z_j/z_i$:
\begin{equation} 
\label{eq:HamiltonianInteractionTerm}
    2V_{ij}(z_i^kz_j^l)= \sum_{n,m\geq0}^{n+m=k+l}z_i^nz_j^m= z_j^{k+l}\sum_{m=0}^{k+l}z_i^{-m}z_j^m= \frac{z_i^{k+l+1}-z_j^{k+l+1}}{z_i-z_j} \equiv h_{ij} z_i^kz_j^l
\end{equation}
so that
\begin{equation}
    V_{ij}(f(z_i,z_j)) = \frac12 \frac{z_i f(z_i,z_i)-z_jf(z_j,z_j)}{z_i-z_j} \, .
\end{equation}
This expression is symmetric under $i \leftrightarrow j$, which allows writing
\begin{equation}
H\Psi=\sum_{i<j}\!\frac{z_i\Psi|_{z_j\to z_i}\!-\!z_j\Psi|_{z_i \to z_j}}{z_i-z_j} \,.
\end{equation}
The Hamiltonian becomes the contact interaction of chiral particles.

\subsection*{First-quantized representation of $\Hmin$}
The Hamiltonian $\Hmin$, with second quantized form
\begin{equation}\label{eq:Hmin}
\Hmin\!=\!\!\!\!\!\!\!\sum_{\substack{n,m,k,l\ge1\\ n+m=k+l}}\!\!\!\!\!\min(n,m,k,l)\,a^\dagger_na^\dagger_ma_ka_l+\sum_{k\ge1}k^2a^\dagger_ka_k \, ,
\end{equation}
has a quadratic and quartic contribution. The second term yields the simple one-body operator $\sum_i\nh_i^2$. For the quartic piece, we apply the identity
\begin{align}
    \frac{x(1-x^k)(1-x^l)}{(1-x)^2} &=x \sum_{i=0}^{k-1} x^i \sum_{j=0}^{l-1} x^j 
    = \sum_{m=0}^{k+l} \min(k+l-m,m,k,l) x^m \nonumber
\end{align}
to $x=z_j/z_i$:
\begin{align}
    V_{ij}(z_i^k z_j^l) &= \sum_{m=0}^{k+l} \min(k+l-m,m,k,l) z_i^{k+l-m} z_j^{m} \nonumber \\
    &= \frac{z_iz_j}{(z_i-z_j)^2} (z_i^k -z_j^k)(z_i^l-z_j^l) 
    = \frac{z_iz_j}{(z_i-z_j)^2}\left( z_i^{k+l}-z_i^kz_j^l - z_i^lz_j^k +z_j^{k+l}\right) \nonumber
\end{align}
Combining the two contributions and noting again the symmetry under $i \leftrightarrow j$, one obtains
\begin{equation}
\Hmin  \Psi=\sum_{i=1}^N \nh_i^2\Psi+2\sum_{i<j}\frac{z_iz_j}{(z_i-z_j)^2}\Big( \Psi|_{z_j\to z_i}+\Psi|_{z_i\to z_j} -(1+s_{ij})\Psi\Big)\, ,
\label{eq:HminFirstQuantization}
\end{equation}
with $s_{ij}$ the operator exchanging the particles $z_i$ and $z_j$.
On symmetric functions, this reduces to
\begin{equation}
\Hmin  \Psi=\sum_{i=1}^N \nh_i^2\Psi+2\sum_{i<j}\frac{z_iz_j}{(z_i-z_j)^2}\Big( \Psi|_{z_j\to z_i}+\Psi|_{z_i\to z_j} -2\Psi\Big)\, .
\label{eq:HminSymmetric}
\end{equation}

\section{Dunkl and Cherednik operators}\label{sec:cherednik}

From here on, the particles are distinguishable, and all operators act on the full space $\cP_N$.
In the Letter we obtain the Dunkl operators of the chiral gas from the Dunkl operators at coupling one \cite{Du89}, by conjugating them with the Vandermonde determinant and removing their poles at coincident points.
Here we show that they commute, and proceed to construct the associated Cherednik operators $Y_i$.
This section furthermore proves that the $Y_i$ commute, are self-adjoint with respect to the Hardy inner product \eqref{eq:inner}, satisfy the relations of the degenerate affine Hecke algebra (Eq.~\letter{12}), and add up to the Hamiltonian plus the momentum (Eq.~\letter{13}).

\subsection*{Dunkl operators}

For $i\ne j$, we consider the divided difference
\begin{equation}\label{eq:kappa}
\kappa_{ij}=\frac{s_{ij}-e_{ij}}{z_i-z_j},\qquad
\kappa_{ij}\,z_i^pz_j^q=z_j^p\,\frac{z_i^q-z_j^q}{z_i-z_j}=\sum_{a=0}^{q-1}z_i^a\,z_j^{p+q-1-a},
\end{equation}
where $e_{ij}f=f|_{z_i\to z_j}$ replaces $z_i$ by $z_j$. In particular, $\kappa_{ij}$ maps polynomials to polynomials since $s_{ij}f$ and $e_{ij}f$ are equal at $z_i=z_j$.
The Dunkl operators of the chiral gas are
\begin{equation}\label{eq:nabla}
\nabla_i=\frac{\partial}{\partial z_i}+\sum_{j\ne i}\kappa_{ij},\qquad 1\le i\le N .
\end{equation}
To show that the $\nabla_i$ commute, we follow the argument of \cite{EM10} which relies on a simple observation: an operator $C$ on $\cP_N$ that commutes with the multiplication by every $z_m$ and annihilates the constant function vanishes on any polynomial, since $Cf=C(f\cdot1)=f\,C1=0$.
Since $\kappa_{ij}1=0$, the operators $\nabla_i$ annihilate the constant function, so it suffices to show that $C_{ik}=[\nabla_i,\nabla_k]$ commutes with every $z_m$. When $i=k$, the statement is trivial since $C_{ii} = 0$ so we assume $i\neq k$. 

By the Jacobi identity,\begin{equation}
\label{eq:Jacobi}
[C_{ik},z_m]=[\nabla_i,[\nabla_k,z_m]]-[\nabla_k,[\nabla_i,z_m]] \, .
\end{equation}
We furthermore note the following commutation relations for the Dunkl operators with the permutations
\begin{equation}
\label{eq:commutationNablaS}
s_{ij}\nabla_i=\nabla_js_{ij} \quad \text{and} \quad s_{ij}\nabla_k=\nabla_ks_{ij} \quad \text{for } k\notin\{i,j\} \, ,\
\end{equation} 
and their commutators with the coordinates follow from $\kappa_{ij}z_j=z_j\kappa_{ij}+s_{ij}$ and $\kappa_{ij}z_i=z_j\kappa_{ij}$:
\begin{equation}\label{eq:nablaz}
[\nabla_i,z_k]=s_{ik}\quad(k\ne i),\qquad [\nabla_i,z_i]=1+\sum_{j\ne i}(e_{ij}-s_{ij}) .
\end{equation}
For $m\notin\{i,k\}$, the Jacobi identity \eqref{eq:Jacobi} implies $[C_{ik},z_m]=[\nabla_i,s_{km}]-[\nabla_k,s_{im}]=0$ which vanishes by \eqref{eq:commutationNablaS}.
For $m=k$, the transpositions in \eqref{eq:nablaz} contribute $-[\nabla_i,s_{ik}]-[\nabla_k,s_{ik}]$, which also vanishes by \eqref{eq:commutationNablaS}, and one is left with
\begin{equation}\label{eq:esum}
[C_{ik},z_k]=\sum_{j\ne k}[\nabla_i,e_{kj}]=[\partial_i+\kappa_{ik},e_{ki}]+\sum_{l\ne i,k}\Big([\kappa_{il},e_{ki}+e_{kl}]+[\kappa_{ik},e_{kl}]\Big),
\end{equation}
where we kept only the terms of $\nabla_i$ that do not commute with $e_{kj}$.
This is the only point where the argument departs from the rational case, where the identity replaces $e_{ij}$, and each term vanishes separately.
For the first, $\kappa_{ik}$ annihilates $e_{ki}f$, which does not depend on $z_k$, and $[\partial_i,e_{ki}] = e_{ki} \partial_k$. Moreover, one can infer from \eqref{eq:kappa} that the divided difference $\kappa_{ik}$, evaluated at coincident points $z_k = z_i$, becomes a derivative so that $e_{ki}\kappa_{ik} = e_{ki} \partial_k$ (remember we assumed $i\neq k$). Combining the two contributions, the first term in \eqref{eq:esum} thus vanishes.
The brackets in the sum involve only the three variables $z_i,z_k,z_l$, and vanish by direct substitution.
Exchanging the roles of $i$ and $k$ gives $[C_{ik},z_i]=0$, and the $\nabla_i$ therefore commute.

\subsection*{Cherednik operators}
The Cherednik operators of the chiral gas are
\begin{equation}\label{eq:Ydef}
Y_i=\nabla_iz_i-1+\sum_{j>i}s_{ij},\qquad 1\le i\le N .
\end{equation}
Using $\kappa_{ij}z_i=z_j\kappa_{ij}$, they can be written as
\begin{equation}\label{eq:Yexplicit}
Y_i=\nh_i+\sum_{j\ne i}\Omega_{ij}-\sum_{j<i}s_{ij},\qquad \Omega_{ij}=z_j\kappa_{ij}+s_{ij},\qquad \Omega_{ij}\,z_i^pz_j^q=\sum_{a=0}^{q}z_i^a\,z_j^{p+q-a} .
\end{equation}
The $Y_i$ manifestly preserve the degree and are self-adjoint: the matrix element of $\Omega_{ij}$ between $z_i^pz_j^{d-p}$ and $z_i^az_j^{d-a}$ is symmetric in $a$ and $p$. In addition, 
\begin{equation}
    (\Omega_{ij}+\Omega_{ji})\,z_i^pz_j^q=h_{ij}z_i^pz_j^q+z_i^qz_j^p  = (h_{ij}+s_{ij})z_i^pz_j^q \, ,
\end{equation}
where $h_{ij}$ is the action of the pair term of $H$ in \eqref{eq:HamiltonianInteractionTerm} in Section~\ref{sec:position}, and the last term is cancelled by the transpositions in \eqref{eq:Yexplicit}.
We therefore obtain
\begin{equation}\label{eq:sumY}
Y_1+\dots+Y_N=H+M ,
\end{equation}
with $M=\sum_i\nh_i$ the total momentum.

 We proceed to demonstrate that the $Y_i$ commute, using the formulation \eqref{eq:Ydef}.
For conciseness, we introduce $ X_i\equiv\sum_{j>i}s_{ij}$, the Jucys-Murphy elements of the symmetric group $S_N$ \cite{Ju74,Mu81}. They commute $[X_i,X_k] = \sum_{l>k}[s_{ik}+s_{il},s_{kl}] =0$ since $s_{ik}+s_{il}$ is symmetric under $k \leftrightarrow l$, where we fixed $i<k$ without loss of generality. Therefore,
\begin{equation}
\label{eq:CommutationYs}
     [Y_i,Y_k] = [\nabla_iz_i,\nabla_kz_k] + [X_i,\nabla_kz_k] + [\nabla_iz_i,X_k] \,.
 \end{equation}
Using the commutativity of the $\nabla_i$ and \eqref{eq:nablaz}, $[\nabla_iz_i,\nabla_kz_k]=s_{ik}(\nabla_iz_i-\nabla_kz_k)$.
For $i<k$, the transpositions in $ X_k$ leave $i$ fixed, so $[\nabla_iz_i, X_k]=0$, while $[ X_i,\nabla_kz_k]=[s_{ik},\nabla_kz_k]=s_{ik}(\nabla_kz_k-\nabla_iz_i)$ which cancels $[\nabla_iz_i,\nabla_kz_k]$ in \eqref{eq:CommutationYs}, yielding $[Y_i,Y_k] =0$.

\textit{Degenerate affine Hecke algebra. }
We show next that the Cherednik operators realize the degenerate affine Hecke algebra through their commutation relations with transpositions. Conjugation by the transposition $s_i=s_{i,i+1}$ exchanges $\nabla_iz_i$ and $\nabla_{i+1}z_{i+1}$, see \eqref{eq:commutationNablaS}, and maps $ X_i=s_i+\sum_{j>i+1}s_{ij}$ to $s_i+ X_{i+1}$. The operators $\nabla_{j}z_{j}$ and $X_j$ with $j\ne i,i+1$ are left invariant by the transposition $s_i$.
This immediately gives the relations of the degenerate affine Hecke algebra \cite{Dr86,Lu89},
\begin{equation}\label{eq:HeckeRelations}
    s_iY_i-Y_{i+1}s_i=1 \quad \text{ for } \quad 1\le i<N, \quad \text{ and } \quad s_iY_j=Y_js_i \quad \text{ for } \quad j\ne i,i+1 .
\end{equation}

Since the $Y_i$ together with $s_i$ satisfy the relations of the degenerate affine Hecke algebra, symmetric polynomials $\Phi(Y)$ are central in the algebra they generate \cite{Lu89, Dr86}. In particular, symmetric functions of the Cherednik operators commute with the permutations $s_i$:
\begin{equation}
    \Phi(Y)s_i = s_i \Phi(Y) \,.
    \label{eq:CommutationSymmetricFunctionsYAndPermutations}
\end{equation}
They thus preserve $\sym$ and commute with $H=\sum_iY_i-M$ because the $Y_i$ commute and preserve the degree of polynomials.

\section{The product formula for $\tilde Y_0$}\label{sec:added}

Unlike their counterparts for the Calogero--Sutherland model, the $Y_i$ are not triangular on the monomials: by \eqref{eq:Yexplicit}, their matrices in this basis are symmetric, with off-diagonal entries $0$ and $1$.
Their joint spectrum is instead obtained by induction on $N$ and $M$.
The present section proves the operator identity at the heart of the induction in $N$, which leads to Eq.~\letter{14}.

\subsection*{Adding a particle $z_0$}
We consider the space of states for $N+1$ distinguishable particles $\cP_{N+1}=\C[z_0,z_1,\dots,z_N]$ and denote by $\tilde Y_0,\tilde Y_1,\dots,\tilde Y_N$ their Cherednik operators, defined by \eqref{eq:Ydef} with the indices running from $0$ to $N$. 
In particular, $\tilde Y_0=\nh_0+\sum_{l=1}^N\Omega_{0l}$. 
The polynomials that do not depend on $z_0$ form a subspace $\cP_N\subset\cP_{N+1}$, physically representing states in which the added particle is at rest, and the orthogonal projection onto it is 
\begin{equation}
\ev f \equiv f|_{z_0=0} \,,
\end{equation}
which removes the dependence on $z_0$ by evaluating the polynomials $f \in \mathcal P_{N+1}$ at $z_0=0$.
On the states of $N$ particles, we define $Y_1,\dots,Y_N$ where the indices in \eqref{eq:Ydef} do not include $0$.

By \eqref{eq:Yexplicit}, the terms of $\tilde Y_l$, $l\ge1$, that involve the particle $0$ add up to $\Omega_{l0}-s_{l0}=z_0\kappa_{l0}$, and $\kappa_{l0}$ annihilates the polynomials that do not depend on $z_0$.
Hence, for $1\le l\le N$,
\begin{equation}\label{eq:stability}
\tilde Y_lf=Y_lf\quad\text{for }f\in\cP_N,\qquad \ev\,\tilde Y_l=Y_l\,\ev \, .
\end{equation}
The operator $\tilde Y_0$, on the other hand, does not preserve $\cP_N$: it sets the added particle in motion.

\subsection*{The raising operator $\Gamma$}
We define the raising operator $\Ga$ and the defect $\Up$ on $f\in\cP_{N+1}$ by
\begin{equation}\label{eq:Gamma}
(\Ga f)(z_0,\dots,z_N)=z_0\,f(z_1,\dots,z_N,z_0),\qquad (\Up f)(z_1,\dots,z_N)=\sum_{l=1}^Nz_l\,f(z_1,\dots,z_N,z_l),
\end{equation}
the arguments of $f$ being listed in the order of the variables $z_0,\dots,z_N$.
The operator $\Ga$ maps the monomials of degree $M-1$ bijectively onto the monomials of degree $M$ that contain $z_0$, so that $\cP_{N+1}^M=\cP_N^M\oplus\Ga\,\cP_{N+1}^{M-1}$ is an orthogonal decomposition.
Its relations with the Cherednik operators are
\begin{equation}\label{eq:CommutationGammaCherednik}
\tilde Y_{l+1}\,\Ga=\Ga\,\tilde Y_l\quad(0\le l\le N-1),\qquad \tilde Y_0\,\Ga=\Ga\,(\tilde Y_N+1)+\Up .
\end{equation}
To see this, we write $\Ga=z_0\tau\equiv z_0s_0\,s_1\cdots s_{N-1}$, where $\tau$ is the cyclic permutation $z_k\to z_{k+1}$, $z_N\to z_0$. (As we shall observe in Section~\ref{ref:Hmin}, $\Gamma$ is closely related to the bosonic shift operation $S$ in \cite{DE26}.)
Conjugation by $\tau$ raises all the indices in \eqref{eq:Ydef} by one, but does not preserve the ordering of the particles in the sums of transpositions: $\tau\tilde Y_l\tau^{-1}=\tilde Y_{l+1}+s_{0,l+1}$ for $l<N$, and $\tau\tilde Y_N\tau^{-1}=\tilde Y_0-\sum_{j\ge1}s_{0j}$.
The extra transpositions are compensated by the commutators of $\tilde Y_{l+1}$ and $\tilde Y_0$ with $z_0$, which follow from \eqref{eq:nablaz}
\begin{equation}\label{eq:Yz}
[\tilde Y_i,z_0]=z_{0}\,s_{i0}\quad(i\ne 0),\qquad
[\tilde Y_0,z_0]=z_0-\sum_{j>0}z_0\,s_{0j}+\sum_{j> 0}z_j\,e_{0j} \, \nonumber
\end{equation}
and the evaluation terms in $[\tilde Y_0,z_0]$ produce the defect $\Up$.

Since $\Ga f$ is a multiple of $z_0$ while $\Up f$ does not depend on $z_0$, applying $\ev$ to the second relation in \eqref{eq:CommutationGammaCherednik} gives $\Up=\ev\,\tilde Y_0\,\Ga$.
Together with \eqref{eq:stability} and the first relation, this yields
\begin{equation}\label{eq:CommutationUpsilonCherednik}
Y_{l+1}\,\Up=\ev\,\tilde Y_{l+1}\tilde Y_0\,\Ga=\ev\,\tilde Y_0\,\Ga\,\tilde Y_l=\Up\,\tilde Y_l\qquad(0\le l\le N-1) .
\end{equation}
The operator $\Ga$ is the raising operator $\Phi$ of the recursion of Knop and Sahi for the Jack polynomials \cite{KS97} (where we account for the reversed convention for the order of the variables in the definition of the Dunkl and Cherednik operators).
In \cite{KS97}, the raising operator $\Phi$ intertwines the Cherednik operators exactly, while in the present case, it does so up to the defect $\Up$. (Note that $\Up$ annihilates wavefunctions that vanish at coincident points, which illustrates that the defect is a product of the contact interaction.)

The same construction applies to the $N$-particle system.
We denote by $\Ga'$ and $\Up'$ the corresponding operators, $(\Ga'g)(z_1,\dots,z_N)=z_1\,g(z_2,\dots,z_N,z_1)$ and $(\Up'g)(z_1,\dots,z_N)=\sum_{l=2}^Nz_l\,g(z_2,\dots,z_N,z_l)$, which satisfy
\begin{equation}\label{eq:primes}
Y_{l+1}\Ga'=\Ga'Y_l\quad(1\le l\le N-1),\qquad Y_1\Ga'=\Ga'(Y_N+1)+\Up' .
\end{equation}

\subsection*{The product formula}
The product formula states that for every $f\in\cP_N$
\begin{equation}\label{eq:product}
\ev\,(1-x\tilde Y_0)^{-1}f=\prod_{l=1}^N \frac{1-xY_l}{1-x(Y_l+1)} \,f
\end{equation}
as an equality between meromorphic functions in $x$.
If $v_y$ is a joint eigenvector of the $Y_l$ with the eigenvalues $y_l$, the scalar product of \eqref{eq:product} with $v_y$, together with $\langle f,g\rangle=\langle f,\ev\,g\rangle$ for $f\in\cP_{N}$ and $g\in\cP_{N+1}$, gives Eq.~\letter{14}:
\[
\big\langle v_y,(1-x\tilde Y_0)^{-1}v_y \big\rangle=\prod_{l=1}^N\frac{1-y_lx}{1-(y_l+1)x}\,\|v_y\|^2 .
\]

\emph{Strategy.}
Consider the function
\begin{equation}\label{eq:RK}
R(x)=\ev\,(1-x\tilde Y_0)^{-1}\big|_{\cP_N},\qquad T(x)=\prod_{l=1}^N\frac{1-xY_l}{1-x(Y_l+1)},
\end{equation}
whose coefficients are degree-preserving operators on $\cP_N$.
Viewed as a power series in $x$, the function $T$ begins with $1$ and is therefore invertible, and \eqref{eq:product} states that $Q=T^{-1}R$ is the identity.
By a version of Dunkl's argument, also used in Section~\ref{sec:cherednik}, it suffices to show that $Q\,1=1$ and that $Q$ commutes with the multiplication by every $z_l$, $1\le l\le N$, to obtain $Qf = f$ for any $f \in \mathcal P_N$.

\emph{Evaluation on constants.}
Since $\tilde Y_0\,1=N$ and $Y_l\,1=N-l$, one has $R\,1=(1-Nx)^{-1}$, while most factors in the product $T\,1$ cancel:
\[
T\,1=\prod_{l=1}^N\frac{1-(N-l)x}{1-(N-l+1)x}=\frac1{1-Nx} .
\]
Hence $Q\,1=1$.

\emph{Symmetries.}
Both $R$ and $T$ commute with the $Y_l$ (for $R$, this uses \eqref{eq:stability}), and therefore with one another. Moreover, they commute with the permutations of $z_1,\dots,z_N$.
For $T$, whose expansion coefficients are symmetric polynomials in the $Y_l$, this was shown in Section~\ref{sec:cherednik}.
For $R$, it follows from the fact that $\tilde Y_0$ commutes, by the Hecke relations \eqref{eq:HeckeRelations}, with $s_1,\dots,s_{N-1}$, which preserve $\cP_N$ and commute with the projection $\ev$ since they do not involve $z_0$. Therefore, the product $Q$ also commutes with all $Y_l$, with $R$ and $T$ separately and with the permutations of $z_1,\dots,z_N$.

\emph{Commutation with the coordinates.}
The main step consists in showing that $Q$ commutes with the raising operator $\Ga'$.
This follows from the relation
\begin{equation}\label{eq:intertwine}
\Ga'\,O =O\;\frac{1-x(Y_1+1)}{1-xY_1}\;\Ga'\;\frac{1-xY_N}{1-x(Y_N+1)} \equiv O \Ga'_x,
\end{equation}
which, as we show below, holds both for $O=R$ and for $O=T$.
Substituting this statement for $O=T$, rewritten as $ \Gamma’_x= T^{-1}\Gamma’ T$, in the relation for $O=TQ=R$ gives 
\begin{equation}
    \Gamma' TQ  = R \Gamma’_x = R T^{-1}\Gamma’ T = TQ T^{-1}\Gamma’ T =  Q \Gamma’ T
\end{equation}
where we used that $Q$ commutes with $T$ in the last equality. Using this property again and multiplying on the right with $T^{-1}$, this yields $\Ga'Q=Q\,\Ga'$.
Now, by definition $\Ga'=z_1\tau'$, with the cyclic permutation $\tau'$ of $z_1,\dots,z_N$ which we have shown earlier commutes with $Q$.
Hence $Q$ commutes also with the multiplication by $z_1$, obtained through $z_1 = \Gamma' \tau'^{-1}$. It then also commutes, by conjugation with the permutations, with the multiplication by every other $z_l$.
This proves \eqref{eq:product}, up to the relation \eqref{eq:intertwine} for $O=T$ and $O=R$.

\emph{Proof of \eqref{eq:intertwine} for $T$.}
The statement for $T$ is proven in a straightforward manner. By  \eqref{eq:primes}, $f(Y_{l+1})\,\Ga'=\Ga'\,f(Y_l)$ for any power series and $1\le l\le N-1$, so that:
\[
T\,\Ga'=\prod_{l=1}^N\frac{1-xY_l}{1-x(Y_l+1)}\;\Ga'=\frac{1-xY_1}{1-x(Y_1+1)}\,\Ga'\prod_{l=1}^{N-1}\frac{1-xY_l}{1-x(Y_l+1)}=\frac{1-xY_1}{1-x(Y_1+1)}\,\Ga' T \frac{1-x(Y_N+1)}{1-xY_N} .
\]
Multiplying on the left by the inverse of the first factor and on the right by the last factor, and using that $T$ commutes with functions of $Y_1$ and $Y_N$, one obtains \eqref{eq:intertwine}.

\emph{Proof of \eqref{eq:intertwine} for $R$.}
Let us introduce the notation $G_l=(1-x\tilde Y_l)^{-1}$ and $\hat G_N=(1-x(\tilde Y_N+1))^{-1}$. Note that $R = \ev \,G_0$. 
We collect the following identities:
\begin{equation}\label{eq:series}
G_0\,s_{0}=s_{0}\,G_1+x\,G_0G_1,\qquad G_1\,\Ga=\Ga\,G_0,\qquad G_0\,\Ga=\Ga\,\hat G_N+x\,G_0\,\Up\,\hat G_N .
\end{equation}
The first is obtained from $(1-x\tilde Y_0)s_0 = s_0(1-x\tilde Y_1)-x$, by the Hecke relations \eqref{eq:HeckeRelations}, and inverting. The other two follow similarly from \eqref{eq:CommutationGammaCherednik}.
Two more relations between the raising/defect operators of $N+1$ and of $N$ particles are useful.
First, 
\begin{equation}\label{eq:link1}
(s_{0}\Ga g)(z_0,\dots,z_N)=z_1\,g(z_0,z_2,\dots,z_N,z_1) \qquad \text{so that}\qquad \ev\,s_{0}\Ga=\Ga'\,\ev .
\end{equation}
When applied to $f\in \mathcal P_N$ embedded in $\mathcal P_{N+1}$, this reduces to $\,s_{0}\Ga f=\Ga'f$. 
Second, for $g\in\cP_N$ embedded in $\mathcal P_{N+1}$, the term $l=1$ of $\Up g=\sum_lz_l\,g(z_2,\dots,z_N,z_l)$ is $\Ga'g$ and the other terms make up $\Up'g$. Together with \eqref{eq:primes} we thus find
\begin{equation}\label{eq:link2}
\Up=Y_1\Ga'-\Ga'Y_N\ \text{ on }\cP_N .
\end{equation}
Now let $f\in\cP_N$.
By \eqref{eq:link1} and the first two relations in \eqref{eq:series},
\[
R\,\Ga'f=\ev\,G_0\Ga'f=\ev\,G_0\,s_{0}\Ga f=\ev\,s_{0}\Ga\,G_0f+x\,\ev\,G_0\,\Ga\,G_0f .
\]
The first term on the right-hand-side is $\Ga'Rf$, by \eqref{eq:link1}.
In the second term, the third relation in \eqref{eq:series} applies and, since $\ev\,\Ga=0$, only the defect survives:
\[
R\,\Ga'f=\Ga'\,Rf+x^2 R \, \Up \hat G_N\,G_0f ,
\]
where we replaced $R = \ev\, G_0$ since $\Up$ maps $\mathcal P_{N+1}$ to $\cP_N$.
Now, $\hat G_N$ commutes with $G_0$ and reduces to $(1-x(Y_N+1))^{-1}$ on $\cP_N$ by \eqref{eq:stability}, while $\Up\,G_0=(1-xY_1)^{-1}\Up$ by \eqref{eq:CommutationUpsilonCherednik}.
This produces the identity
\begin{equation}\label{eq:key}
R\,\Ga'-\Ga'R=x^2\,R\;\frac1{1-xY_1}\;\Up\;\frac1{1-x(Y_N+1)}\qquad\text{on }\cP_N .
\end{equation}
Finally, we substitute \eqref{eq:link2} and write
$R\,\Ga'=R\,(1-xY_1)^{-1}(1-xY_1)\,\Ga'\,\big(1-x(Y_N+1)\big)\big(1-x(Y_N+1)\big)^{-1}$. Combining the numerators of the two sides of \eqref{eq:key} then gives
\[
R\,\frac{1-x(Y_1+1)}{1-xY_1}\;\Ga'\;\frac{1-xY_N}{1-x(Y_N+1)} =\Ga'R \, ,
\]
which demonstrates \eqref{eq:intertwine} for $O=R$.

\section{The joint spectrum of the Cherednik operators}\label{sec:spectrum}

The ingredients introduced in the previous section allow us to construct a complete set of joint eigenvectors for the Cherednik operators of $N$ particles, by induction on $N$ and $M$. We show that the joint eigenvalues on $\cP_N^M$ are the sequences $y$ of $N$ distinct non-negative integers whose `cluster momenta', i.e.~elements $y_i$ such that $y_i-1$ does not appear to the right of $y_i$ in the sequence, add up to $M$, and that the eigenvalue of the Hamiltonian $H$ is the sum of the other entries. The set of all such sequences is denoted by $\mathcal Y_{N,M}$ and the size of this set is equal to ${M+N-1 \choose N-1}$. This is the dimension of $\cP_N^M$, and the spectrum is therefore simple.

The idea is to construct the eigenvectors in the $N+1$-particle sector at degree $M$ recursively from the eigenvectors in $\mathcal P_N^M$ and $\mathcal P_{N+1}^{M-1}$. We first solve the eigenvalue problem in the base cases at $N=1$ and  $M=0$ and verify that the spectrum is simple (it is one-dimensional) and given by the set $\mathcal Y_{N,M}$. For one variable, $Y_1=M$ on $\C z_1^M$, and $\mathcal Y_{1,M}=\{(M)\}$. For $M=0$, $\mathcal P_N^0=\mathbb C$ and $Y_i\,1=N-i$, while $\mathcal Y_{N,0}=\{(N-1,\dots,1,0)\}$.

We next explain how the elements of $\mathcal Y_{N+1,M}$ can be constructed from $\mathcal Y_{N,M}$ and $\mathcal Y_{N+1,M-1}$, and give the recursive relation between the associated eigenvectors. We distinguish two cases: given an element $y'\equiv(y_0,y)\in \mathcal Y_{N+1,M}$ with $y$ an $N$-component sequence and $y_0$ an integer, one either has $y\in \mathcal Y_{N,M}$ or $y\notin \mathcal Y_{N,M}$. Suppose first that $y\notin \mathcal Y_{N,M}$. Such sequences $y'$ are in one-to-one correspondence with elements $w' = (w,t)\in\mathcal Y_{N+1,M-1}$ with the $N$-particle sequence $w$ not in $\mathcal Y_{N,M}$. More specifically, the bijection relates $y'=(y_0,y)$ with $w' = (y,y_0-1)$ as we now discuss. First, it is useful to note the simple relation between the sum of cluster momenta for an $N$-particle sequence and the $N+1$-particle sequence obtained from it by adding a particle at the front or at the back:
\begin{align}
\label{eq:relation1}
M(u,w) &= M(w) + 
\begin{cases}
  u     & \text{if } u-1 \notin w, \\
  0      & \text{if } u-1 \in w,
\end{cases} \\
M(w,t) &= M(w) + 
\begin{cases}
  t     & \text{if } t+1 \notin w, \\
  -1      & \text{if } t+1 \in w.
\end{cases} 
\label{eq:relation2}
\end{align}
Take $y'=(y_0,y) \in \mathcal Y_{N+1,M}$ with $y\notin \mathcal Y_{N,M}$. From \eqref{eq:relation1} and $M = M(y_0,y) \neq M(y)$, we deduce three things:
\begin{itemize}
    \item $y_0-1\notin y$, 
   \item $y_0 \neq 0$, 
   \item $M(y) = M-y_0$.
\end{itemize}
Therefore, $y_0 -1 \geq 0$ and $w' = (y,y_0-1)$ is thus an allowed sequence of distinct nonnegative integers and $M(y,y_0-1) = M(y) + y_0 -1 = M-1$, since $y_0 \notin y$ by construction. Hence, $w'\in \mathcal{Y}_{N+1,M-1}$ which proves one direction of the bijection. Consider now the other direction with $w'=(w,t) \in \mathcal Y_{N+1,M-1}$ and $w\notin \mathcal Y_{N,M}$. From \eqref{eq:relation2} and $M-1 = M(w,t) \neq M(w)-1$, we conclude:
\begin{itemize}
    \item $t +1 \notin w$, 
   \item $t \notin w$ (or else $w'$ is not allowed), 
   \item $M(w) = M-1-t$.
\end{itemize}
From these facts, we conclude that $(t+1,w)$ is an allowed sequence for $N+1$ particles and $M(t+1,w) = M(w) + t+1 = M $, such that $(t+1,w) \in \mathcal Y_{N+1,M}$. This completes the argument and shows the validity of the correspondence.

We now explain how the eigenvector $v_{y'}$ corresponding to $y' \in \mathcal{Y}_{N+1,M}$ with $y\notin \mathcal{Y}_{N,M}$ is obtained from $v_{(y,y_0-1)} \in \mathcal P_{N+1}^{M-1}$ by the action of the raising operator $\Gamma$ introduced in \eqref{eq:Gamma}. The commutation relations of the Cherednik operators and the raising operator \eqref{eq:CommutationGammaCherednik} imply that 
\begin{equation}
    \tilde Y_i \Gamma v_{(y,y_0-1)} = \Gamma \tilde Y_{i-1} v_{(y,y_0-1)} = y_i  \Gamma v_{(y,y_0-1)} \quad \text{ for }  i=1,\dots,N \,. 
\end{equation}
For $i=0$ we appear to get a contribution from the defect $\Upsilon$:
\begin{equation}
    \tilde Y_0 \Gamma v_{(y,y_0-1)} = \left(\Gamma (\tilde Y_{N}+1) + \Upsilon\right) v_{(y,y_0-1)} = y_0  \Gamma v_{(y,y_0-1)}  + \Upsilon v_{(y,y_0-1)} \,. 
\end{equation}
 However, the defect contribution vanishes exactly, since otherwise $\Upsilon v_{(y,y_0-1)} \in \mathcal P_{N}^M$ would be an eigenvector of ${Y}_j$ with $j=1,\dots,N$ with eigenvalue sequence $y$ due to \eqref{eq:CommutationUpsilonCherednik}:
\begin{equation}
    {Y}_j \Upsilon v_{(y,y_0-1)}= \Upsilon \tilde {Y}_{j-1} v_{(y,y_0-1)} = {y}_{j} \Upsilon v_{(y,y_0-1)} \quad \text{ for }  j=1,\dots,N \,.
\end{equation}
 This is in contradiction with our assumption $y\notin \mathcal Y_{N,M}$, so that $\Upsilon v_{(y,y_0-1)}  =0$ which demonstrates that $\Gamma v_{(y,y_0-1)} $ is an eigenvector with eigenvalue $y'=(y_0,y)$. (Note that $y_0-1$ is a cluster momentum in the sequence $(y,y_0-1)$ because it is the last entry; upon raising, $y_0$ replaces $y_0-1$ as a cluster momentum since $y_0-1 \notin y$.)

We turn next to elements $y'=(y_0,y)\in \mathcal Y_{N+1,M}$ with $y\in\mathcal Y_{N,M}$. The possible values of $y_0$ must be such that $M(y_0,y)=M(y)$ and hence, from \eqref{eq:relation1}, two options exist: $y_0-1 \in y$ or $y_0=0$ if $0$ is not already in $y$. If we organize the elements of $y$ in ascending order, and note their lists of consecutive integers as $\{\sigma_a,\sigma_a+1,\dots, \sigma_a+\mu_a-1\}$ with length $\mu_a$ and $a=1,\dots,r$ labelling the lists, we find $r$ possible values $\sigma_a+\mu_a$ for $y_0$ when $0\in y$ and $r+1$ otherwise, including $y_0=0$. To see that these candidate values indeed correspond to eigenvalues of the $N+1$-particle Cherednik operators, we consider the unique vector $v_y \in \mathcal{P}_{N}^M$ with $y\in \mathcal Y_{N,M}$ embedded in $\mathcal{P}_{N+1}^M$ which lies in the joint eigensubspace $E_y$ of $N$ of the $N+1$-particle Cherednik operators $\tilde Y_j$ for $j=1,\dots,N$ by virtue of \eqref{eq:stability}. We then use the product formula \eqref{eq:product} proven in the previous section, applied to $v_y$:
\begin{equation}\label{eq:spectralIdentity}
\big\langle v_y,(1-x\tilde{Y}_0)^{-1}v_y\big\rangle=\prod_{l=1}^N\frac{1-y_lx}{1-(y_l+1)x}\,\|v_y\|^2 
\end{equation}
which determines the support of $v_y$ on the individual eigenvectors $v_{(u,y)} \in \mathcal{P}_{N+1}^M$ of the entire set of Cherednik operators, including $\tilde Y_0$, as well as the potential values for $u$ through matching the simple poles on either side of the equation:
\begin{equation} 
\sum_u\frac{\|v_y^{(u)}\|^2}{1-ux}=\prod_{a=1}^r\frac{1-\sigma_ax}{1-(\sigma_a+\mu_a)x}\,\|v_y\|^2 ,
\end{equation}
with $v_y^{(u)}$ the support of $v_y$ on the eigenvector $v_{(u,y)}$.
On the right-hand-side, a list of consecutive quantum numbers $\sigma_a,\dots,\sigma_a+\mu_a-1$ contributes a factor $(1-\sigma_a x)/(1-(\sigma_a+\mu_a) x)$, which implies the eigenvalues $\sigma_a+\mu_a$, as well as the eigenvalue $0$ when $\sigma_a \neq 0$ for all $a$ (and thus $0 \notin y$), for $\tilde Y_0$ within $E_y$. The support  $v_y^{(y_0)}$ with $y_0 = \sigma_a+\mu_a$ is clearly nonvanishing, since the two sides of the equation are rational in $x$ and can be considered in the limit of $x$ towards any of the poles which isolated the wanted support:
\begin{equation}
    \|v_y^{(y_0)}\|^2=\lim_{x\to1/y_0}(1-y_0x)\prod_b\frac{1-\sigma_bx}{1-(\sigma_b+\mu_b)x}\,\|v_y\|^2=\frac{\prod_b(y_0-\sigma_b)}{y_0\prod_{b\ne a}(y_0-\sigma_b-\mu_b)}\,\|v_y\|^2\neq0 \,.
\end{equation}
In the case $0\notin y$, a similar argument works for $y_0=0$ with $x \rightarrow \infty$ shows that 
\begin{equation}
    \|v_y^{(0)}\|^2=\lim_{x\to \infty}\prod_b\frac{1-\sigma_bx}{1-(\sigma_b+\mu_b)x}\,\|v_y\|^2=\|v_y\|^2 \prod_{b}\frac{ \sigma_b}{(\sigma_b+\mu_b)}\,\neq0 \,.
\end{equation}
The eigenvectors $v_{(y_0,y)}$ are obtained by projection
\begin{equation}
v_{(y_0,y)} = \prod_{u\neq y_0} \frac{\tilde Y_0-u}{y_0-u} v_y
\end{equation}
where $u$ runs over all possible values of $y_0$.

The only remaining question is whether the above two steps give all joint eigenvectors in $\mathcal P_{N+1}^M$. 
They give one eigenvector for each element of $\mathcal Y_{N+1,M}$, and these are linearly independent since their joint eigenvalues are distinct.
On the other hand, $\mathcal P_{N+1}^M=\mathcal P_N^M\oplus\Gamma\,\mathcal P_{N+1}^{M-1}$ has dimension $|\mathcal Y_{N,M}|+|\mathcal Y_{N+1,M-1}|$, by the induction hypothesis.
The eigenvectors thus form a basis if
\begin{equation}\label{eq:count}
    |\mathcal Y_{N+1,M}| = |\mathcal Y_{N,M}| + |\mathcal Y_{N+1,M-1}|\, .
\end{equation}
To verify this, we fix $y$ and compare the elements $(y_0,y)$ of $\mathcal Y_{N+1,M}$ with the elements $(y,t)$ of $\mathcal Y_{N+1,M-1}$.
For $y\notin\mathcal Y_{N,M}$, we have shown that they are in one-to-one correspondence.
For $y\in\mathcal Y_{N,M}$, $y_0$ takes the values $\sigma_a+\mu_a$, as well as $0$ if $0\notin y$.
As for $t$, \eqref{eq:relation2} shows that $M(y,t)=M(y)-1$ requires $t+1\in y$; since $t\notin y$, $t$ takes the values $\sigma_a-1$, except for $\sigma_a=0$.
With $r$ the number of lists of consecutive integers upon sorting
$y$, there are thus $r$ values of $y_0$ and $r-1$ values of $t$ if $0\in y$, and $r+1$ and $r$ otherwise: in both cases, one more element $(y_0,y)$ than elements $(y,t)$.
Summing over $y$ gives \eqref{eq:count}.
This is Pascal's rule, with boundary conditions
$|\mathcal Y_{1,M}|=|\mathcal Y_{N,0}|=1$.
Therefore,
$|\mathcal Y_{N,M}|={M+N-1\choose N-1} = \dim \mathcal P_N^M$.
The joint spectrum on $\mathcal P_{N+1}^M$ is therefore simple and given by $\mathcal Y_{N+1,M}$, which completes the induction.


\section{The bosonic and fermionic subspaces}\label{sec:bosfer}

We showed that the joint eigenvectors $v_y$ of the Cherednik operators of $N$ distinguishable particles are labeled by a sequence $y$ of $N$ distinct, nonnegative integers with any choice of ordering allowed, denoting their eigenvalues $Y_i v_y = y_i v_y$. We show that the symmetrization of these eigenvectors is nonzero if and only if the elements of each list of consecutive integers in $y$ appear in decreasing order, i.e.~if $y_k=y_i+1$ implies $k<i$. Up to normalization, the nonvanishing symmetrizations depend only on the set $\mathbb{S}$ of the entries of $y$, and they define a single bosonic eigenstate $f_{\mathbb{S}}$ for each set $\mathbb{S}$ of $N$ distinct nonnegative integers. Analogously, the antisymmetrization of $v_y$ is nonzero if and only if the elements of each list of consecutive integers in $y$ appear in increasing order. Remarkably, it is then proportional to the Slater determinant built on the set $\mathbb{S}$.

\subsection*{Bosons}
The goal is to show that the following two statements hold for the symmetrization $Pv_y(z) \equiv \frac{1}{N!} \sum_{\sigma \in S_N} v_y(\sigma z)$:
\begin{itemize}
    \item $Pv_y$ is nonzero iff $y$ contains lists of consecutive integers in strictly decreasing order,
    \item \textit{nonvanishing} symmetrizations associated to the same set $\mathbb{S}$ are proportional to one another $Pv_y \sim  Pv_{s_iy}$.
\end{itemize} 
Together, these imply that there is a unique symmetric eigenstate of the chiral bosonic gas labelled by a set $\mathbb{S}$ of $N$ nonnegative integers, whose degree equals the sum of the cluster momenta (i.e.~the starts of the lists of consecutive integers). 

We first note that the Hecke relations \eqref{eq:HeckeRelations} imply that the following combination
\begin{equation}
\label{eq:vprime}
    v' = \frac{v_y}{y_i - y_{i+1}} - s_i v_y
\end{equation}
is proportional to the eigenvector $v_{s_iy}$ or is zero. Indeed, for $j$ different from $i$ and $i+1$, $Y_j$ commutes with $s_i$ so  $Y_j v' = y_j v'$. Furthermore, for $j=i$ one uses $Y_is_i-s_iY_{i+1}=1$ to find
\begin{equation}
    Y_i v' = \frac{y_i v_y}{y_i - y_{i+1}} - y_{i+1} s_i  v_y - v_y =  y_{i+1} v' \,
\end{equation}
and for $j=i+1$, $s_iY_i-Y_{i+1}s_i=1$ implies
\begin{equation}
    Y_{i+1} v' = \frac{y_{i+1} v_y}{y_i - y_{i+1}} - y_{i} s_i  v_y + v_y =  y_{i} v' \,,
\end{equation}
so that $v'=av_{s_iy}$. When $|y_i - y_{i+1}| > 1$, we find that $a\neq0$  since otherwise $v_y = (y_i-y_{i+1}) s_i v_y $ and this would imply $(y_i-y_{i+1})^2=1$, contradicting the starting assumption. We note that swapping $y_i$ and $y_{i+1}$ in that case leaves the list of cluster momenta unchanged. When $|y_i - y_{i+1}| = 1$, swapping $y_i$ and $y_{i+1}$ modifies the list of cluster momenta in a way that necessarily changes the degree of the polynomial, which is a transformation of $v_y$ that cannot be obtained from the interchange of $z_i$ and $z_{i+1}$ alone, therefore $a=0$ and $v_y = (y_i-y_{i+1}) s_i v_y $. 

To show which orderings $y$ of a set $\mathbb{S}$ survive symmetrization, we first show that $Pv_y$ and $P v_{s_i y}$ are proportional if $|y_i - y_{i+1} |>1$. We found earlier in that case that $\frac{v_y}{y_i - y_{i+1}} - s_i v_y = a v_{s_iy}$, so that $P v_{s_i y} = b P v_y$ with $b\neq 0$, where we used $P = P s_i$. Symmetrization of two Cherednik eigenvectors with eigenvalue sequences that are related by the exchange of adjacent
entries that differ by at least two units are thus proportional.
We proceed to consider sequences $y$ with a pair of adjacent Cherednik eigenvalues that increase by one unit $y_i - y_{i+1} = -1$; in that case we found $v_y = - s_i v_y $ and their symmetrization thus vanishes since $P v_y = -P s_i v_y = - P v_y=0$. This argument generalizes to any sequence $y$ with a pair of integers ($y_i,y_k$), not necessarily adjacent, that differ by one unit and are placed in increasing order, i.e.~$ y_i$ and $ y_k = y_i + 1$ with $k>i$. The symmetrization of such eigenvectors also vanishes, since $y$ can be transformed into a sequence $y'$ with $y'_i - y'_{i+1} = -1$  by permutations of adjacent entries whose values differ by at least two. We have shown that $Pv_y$ and $Pv_{y'}$ give, up to normalization, the same polynomial, with $Pv_{y'} = 0$. The symmetrization of $v_y$ is therefore also zero. In conclusion, only sequences with runs of consecutive integers occurring in decreasing relative order can survive symmetrization. 
Moreover, different such sequences $y \in \mathcal Y_{N,M} $ associated with the same set $\mathbb{S}$ are proportional to one another and we can thus conventionally define $f_\mathbb{S} = Pv_y$ with the sequence $y$ where elements of $\mathbb{S}$ are sorted in decreasing order. This corresponds to the organization of the elements of the set $\mathbb{S}$ by their runs of consecutive integers $(\sigma_a,\dots,\sigma_a+\mu_a-1)$, with $\sigma_a+\mu_a<\sigma_{a+1}$, but read from right to left. 

It is clear that the symmetrizations of all the Cherednik eigenvectors span the symmetric space $\Lambda_N$, since any symmetric polynomial $f\in\Lambda_N \subset \mathcal P_{N}$ can be expanded in the nonsymmetric polynomials $v_y$ \textit{and} satisfies $f = Pf$, so that
\begin{equation}
    f = P f = \sum_y c_y P v_y \,.
\end{equation}
If we also demonstrate that the number of sets $\mathbb{S}$ of $N$ nonnegative and distinct integers whose starts $\sigma_a$ sum up to $M$ equals the dimension of $\Lambda_N^M$, we can conclude that all the bosonic wavefunctions $f_{\mathbb{S}}$ are nonzero and that the set $f_{\mathbb{S}}$ with $M(\mathbb{S}) = M$ forms a basis for $\Lambda_N^M$. 
The counting argument can be most easily verified by noting that the exclusion rule $\sigma_a+\mu_a<\sigma_{a+1}$ coincides with the condition for a Young tableau of a partition of $M$ units into at most $N$ parts to be valid in \cite{DE26b} (see Eq. (35)), and the dimension of $\Lambda_N^M$ is equal to the number of such partitions.

We thus obtain that the states $f_{\mathbb{S}} = Pv_y$, keeping only the elements $y\in \mathcal{Y}_{N,M}$  sorted in decreasing order, define a basis for the bosonic subspace $\Lambda_{N}^M$. By \eqref{eq:CommutationSymmetricFunctionsYAndPermutations}, they are joint eigenfunctions of the symmetric functions of the Cherednik operators $\Phi(Y)$:
\begin{equation}
    \Phi(Y) f_{\mathbb{S}} =  \frac{1}{N!} \sum_{\sigma \in S_N} \Phi(Y)  \,  \sigma v_y( z) =  \frac{1}{N!} \sum_{\sigma \in S_N}   \sigma  \, \Phi(Y) v_y( z) =     \Phi(\mathbb{S}) f_{\mathbb{S}} \, .
\end{equation}
The simplicity of the spectrum of the bosonic conservation laws follows from the standard observation that the first $N$ power sums of $N$ variables determine the values of the variables separately, and their joint spectrum is simple.

\subsection*{Fermions}
Following similar steps, we aim to show that the antisymmetrization $P_A v_y \equiv \frac{1}{N!}\sum_{\sigma \in S_N} \text{sgn}(\sigma) \, v_y(\sigma z)$ of the nonsymmetric eigenvectors $v_y$ satisfy:
\begin{itemize}
    \item $P_Av_y$ is nonzero iff $y$ contains lists of consecutive integers in strictly increasing order,
    \item nonzero antisymmetrizations associated to the same set $\mathbb{S}$ are proportional to one another $P_Av_y \sim  P_Av_{s_iy}$ and, in particular, produce Slater determinants.
\end{itemize} 
The main difference with the bosonic case is that $P_As_i = -P_A$. Therefore, to understand which eigenvectors $v_y$ have vanishing antisymmetrizations, we now consider the case where the eigenvalues of two neighboring particles decrease by one unit $y_i - y_{i+1} = 1$, which implies $v_y = s_i v_y $ so that $P_A v_y = P_A s_i v_y = - P_A v_y=0$. From this, we immediately conclude by analogy that $P_A v_y$ is nonvanishing only if $y$ has lists of consecutive integers in strictly increasing order, in which case the antisymmetrization produces an antisymmetric polynomial $a_{\mathbb{S}} \sim P_A v_y$ that spans the same direction irrespectively of the choice of ordering of $y$ (as long as the consecutive integers appear in increasing order). 

We proceed with showing that the Slater determinant $\det(z_i^{s_j})$, with $s_i$ the elements of $\mathbb{S}$ sorted as $s_1>\dots>s_N$, is also an eigenvector of symmetric functions $\Phi(Y)$ of the Cherednik operators with eigenvalues $\Phi(\mathbb{S})$.
We start by writing a standard relation between Slater determinants and Schur polynomials $s_\nu$: 
\begin{equation}\label{eq:slater}
    \det(z_i^{s_j}) = \Delta s_\nu \quad \text{ with } \quad \nu_i=s_i-(N-i) \, .
\end{equation} 
  Then, we use that the Cherednik operators of the Gérard-Grellier chiral gas are related to the Cherednik operators of the Calogero-Sutherland model \cite{LV96,KS97} at $\alpha=1$ by intertwining with the Vandermonde factor
\begin{equation}\label{eq:xi}
Y_i(\Delta g)=\Delta\,\xi_ig,\qquad \xi_i=\hat n_i+\sum_{j\ne i}\frac{z_i}{z_i-z_j}(1-s_{ij})+\sum_{j<i}s_{ij}.
\end{equation}
Therefore, $\Phi(Y)\det(z_i^{s_j})=\Delta\,\Phi(\xi)\,s_\nu$. 
Symmetric combinations of the Cherednik operators $\Phi(\xi_i)$ have Jack polynomials $J^\alpha_\nu$ as joint eigenvectors with eigenvalues $\Phi(\mathbb{S})$, which (with elements of $\mathbb{S}$ related to $\nu$ as in \eqref{eq:slater}), up to a proportionality factor, reduce to Schur polynomials at $\alpha = 1$. We thus find 
\[
\Phi(Y)\det(z_i^{s_j})=\Delta \Phi(\mathbb{S})s_\nu =  \Phi(\mathbb{S}) \det(z_i^{s_j}) \, .
\]
By simplicity of the spectrum, we conclude that $a_{\mathbb{S}} \sim \det(z_i^{s_j})$.


\section{The spectrum of $\Hmin$}
\label{ref:Hmin}

We show that $\Hmin$, extended to distinguishable particles, acts on the joint eigenvectors $v_y$ of the Cherednik operators by the sum of the squares of the cluster momenta of $y$. The proof follows the same induction presented in Section~\ref{sec:spectrum}.

\subsection*{Adding a particle}
We consider the action of $\Hmin$ extended  to all of $\cP_N$:
\begin{equation}\label{eq:X2}
\Hmin=\sum_{i=1}^N\nh_i^2+2\sum_{i<j}h^{\min}_{ij},\qquad h^{\min}_{ij}\,z_i^kz_j^l=\frac{z_iz_j}{(z_i-z_j)^2}\,(z_i^k-z_j^k)(z_i^l-z_j^l),
\end{equation}
which commutes with the permutations and reduces to \eqref{eq:HminSymmetric} on $\sym$, and let $\tilde H_{\min}=\Hmin+\nh_0^2+2\sum_{j\ge1}h^{\min}_{0j}$ be the operator of the $N+1$ particles $z_0,\dots,z_N$.
Since $h^{\min}_{0j}$ vanishes on the monomials without dependence on $z_0$:
\begin{equation}\label{eq:stabilityX}
\tilde H_{\min} f=\Hmin f\quad\text{for }f\in\cP_N .
\end{equation}
Relying on the form $\Gamma = z_0 \tau$ for the raising operator, after a sequence of algebraic manipulations one can show the following identity:
\begin{equation}\label{eq:raisingX}
\tilde H_{\min}\,\Ga=\Ga\,\big(\tilde H_{\min} +2\tilde Y_N+1\big) .
\end{equation}
Applied to an eigenvector of $\tilde Y_N$ with eigenvalue $t$, $\Ga$ thus increases the eigenvalue of $\tilde H_{\min}$ by $2t+1=(t+1)^2-t^2$.
The identity \eqref{eq:raisingX} generalizes the intertwining relation between the shift $S$ and $\Hmin$ used in \cite{DE26}. Indeed, iterating \eqref{eq:raisingX} $N+1$ times together with \eqref{eq:CommutationGammaCherednik} and \eqref{eq:sumY}, gives
\[
\tilde H_{\min} \,\Ga^{N+1}=\Ga^{N+1}\big(\tilde H_{\min}+2H+2M+N+1\big),
\]
where $\Ga^{N+1}$ is the multiplication by $z_0z_1\cdots z_N$, which preserves the symmetric polynomials and raises the momentum of every boson by one unit. For $N$ bosons, we recover $\Hmin\,S = S \,(\Hmin+2H+2M+N)$ of \cite{DE26}, with $S=\Gamma^N= z_1\cdots z_N$.

\subsection*{The induction}
Let $C(y)$ be the set of cluster momenta of a sequence $y$ of distinct non-negative integers, and $M_2(y)$ the sum of their squares.
The relations \eqref{eq:relation1} and \eqref{eq:relation2} are straightforward to generalize to $C(y)$ and $M_2(y)$, yielding
\begin{equation}\label{eq:relationSets}
C(u,w)=\begin{cases}C(w)\cup\{u\} & \text{if } u-1\notin w,\\ C(w) & \text{if } u-1\in w,\end{cases}\qquad
C(w,t)=\begin{cases}C(w)\cup\{t\} & \text{if } t+1\notin w,\\ \big(C(w)\setminus\{t+1\}\big)\cup\{t\} & \text{if } t+1\in w,\end{cases}
\end{equation}
and
\begin{equation}\label{eq:relationSquares}
M_2(u,w)=M_2(w)+\begin{cases}u^2 & \text{if } u-1\notin w,\\ 0 & \text{if } u-1\in w,\end{cases}\qquad
M_2(w,t)=M_2(w)+\begin{cases}t^2 & \text{if } t+1\notin w,\\ t^2-(t+1)^2 & \text{if } t+1\in w.\end{cases}
\end{equation}

We show by induction on $N$ and $M$ that $\Hmin$ is diagonal on the joint eigenbasis of the Cherednik operators, with eigenvalues $\Hmin v_y=M_2(y)\,v_y$ for $y\in\mathcal Y_{N,M}$.

\textit{Base cases.} The base cases are $\Hmin z_1^M=M^2z_1^M$ for $\mathcal P_1^M$ and $\Hmin \,1=0$ for $\mathcal P_N^0$.

\textit{Induction.} Suppose that the statement holds on $\cP_N^M$ and on $\cP_{N+1}^{M-1}$, and let $(y_0,y)\in\mathcal Y_{N+1,M}$. We distinguish the two cases of Section~\ref{sec:spectrum}.

If $y\notin\mathcal Y_{N,M}$, then $v_{(y_0,y)}=\Ga v_{(y,y_0-1)}$, with $y_0\notin y$ and $y_0-1\notin y$. By \eqref{eq:raisingX}, the induction hypothesis on $\cP_{N+1}^{M-1}$ and \eqref{eq:relationSquares},
\[
\tilde H_{\min}\,v_{(y_0,y)}=\big(M_2(y,y_0-1)+2y_0-1\big)\,v_{(y_0,y)}=\big(M_2(y)+y_0^2\big)\,v_{(y_0,y)}=M_2(y_0,y)\,v_{(y_0,y)} .
\]

If $y\in\mathcal Y_{N,M}$, then $v_{(y_0,y)}$ lies in the joint eigenspace $E_y\subset\cP_{N+1}^M$ of $\tilde Y_1,\dots,\tilde Y_N$ with the eigenvalues $y$.
By \eqref{eq:stability} and \eqref{eq:CommutationGammaCherednik}, $E_y$ is spanned by $v_y$ and by the vectors $\Ga v_{(y,t)}$ with $(y,t)\in\mathcal Y_{N+1,M-1}$, for which $t+1\in y$ by \eqref{eq:relation2}, since $M(y)=M$.
By \eqref{eq:stabilityX}, \eqref{eq:raisingX}, the induction hypothesis and \eqref{eq:relationSquares},
\[
\tilde H_{\min}\,v_y=M_2(y)\,v_y,\qquad \tilde H_{\min}\,\Ga v_{(y,t)}=\big(M_2(y,t)+2t+1\big)\,\Ga v_{(y,t)}=M_2(y)\,\Ga v_{(y,t)} ,
\]
so that $\tilde H_{\min}$ acts on the subspace $E_y$ as the number $M_2(y)$. Since $y_0-1\in y$ or $y_0=0$, $M_2(y_0,y)=M_2(y)$, which completes the induction.

Thus $\Hmin$ is diagonal on the joint eigenvectors, and commutes with the $Y_i$ and with $H=\sum_iY_i-M$.
The bosonic state $f_{\mathbb S}$ is a combination of $v_y$ whose cluster momenta are the starts $\sigma_a$ of the lists of $\mathbb S$ (cf.~Section~\ref{sec:bosfer}), so that
\begin{equation}\label{eq:HminSpectrum}
\Hmin f_{\mathbb S}=\sum_a\sigma_a^2\,f_{\mathbb S} .
\end{equation}